\documentclass{article}
 
\usepackage{arxiv}
 
\usepackage[utf8]{inputenc}
\usepackage[T1]{fontenc}
\usepackage{hyperref}
\usepackage{url}
\usepackage{booktabs}
\usepackage{amsmath}
\usepackage{amssymb}
\usepackage{amsfonts}
\usepackage{amsthm}
\usepackage{subcaption}
\RequirePackage[authoryear]{natbib}
\usepackage{bm}
\usepackage{nicefrac}
\usepackage{microtype}
\usepackage{graphicx}
\usepackage{algorithm, algorithmicx, algpseudocode}
\usepackage[dvipsnames, svgnames]{xcolor}
\usepackage{multirow}
\usepackage{dsfont}
\usepackage{booktabs, makecell}
 
\usepackage{tikz}
\usetikzlibrary{automata, positioning, arrows.meta}

\RequirePackage{mathtools}
\mathtoolsset{showonlyrefs=true}

\title{Bayesian shape analysis of closed outlines with a latent spline boundary and thin-plate spline warping}

\author{
Gian Mario Sangiovanni \\
  Sapienza University of Rome\\
\texttt{gianmario.sangiovanni@uniroma1.it} \\
   \And
Johannes Brachem \\
University of Gottingen \\
  \texttt{brachem@uni-goettingen.de} \\
  \And
   Alejandro Pereira \\
  University of Gottingen \\
  \texttt{alejandro.pereira@uni-goettingen.de}  \\
  \And
 Gianluca Mastrantonio \\
  Politecnico di Torino\\
\texttt{gianluca.mastrantonio@polito.it} \\ 
    \And
 Giovanna Jona Lasinio\\
Sapienza University of Rome\\
\texttt{giovanna.jonalasinio@uniroma1.it} \\
    \AND
    Thomas Kneib \\
  University of Gottingen \\
  \texttt{tkneib@uni-goettingen.de} 
}

\begin{document}
\maketitle
\begin{abstract}
In geometric morphometrics, outlines are often recorded at a finite set of corresponding landmarks, while the object of interest is the whole boundary. We propose a Bayesian hierarchical model for samples of planar closed curves observed at corresponding points, in which each outline is a deformation of a common latent boundary. The common boundary is a star-shaped curve whose log-radius is represented by periodic cubic B-splines, with priors encouraging smoothness and approximate symmetry; the landmark positions along it are estimated jointly with the spline coefficients. Individual outlines arise from smooth random deformations of the plane, with a bending-energy prior and a thin-plate spline representation, so that, unlike the common boundary, they need not be star-shaped. A Gaussian component describes the residual variation at the landmarks, and inference is invariant to the position, orientation and size of each outline. In simulations, the common boundary is recovered well under different intensities of individual deformation. In an application to four \emph{Diplodus} species at two life stages, life stage accounts for about two thirds of the variability among the mean shapes. We further illustrate the model on European beech leaves from trees subjected to different treatments and on fossil trilobite outlines.
\end{abstract}

\section{Introduction}\label{sec:intro}

In geometric morphometrics, shape differences among specimens have been used to study phenotypic differentiation between populations and species \citep{adams2000ecological, colangelo2019developmental} and the variety of leaf forms in plant systematics \citep{Morello_Sassone_Lopez_2018}. These applications typically rely on corresponding anatomical landmarks, sometimes completed by semilandmarks along an outline \citep{bookstein1997landmark}, and shape is defined as the leftover geometrical information  after translation, rotation and scale have been removed \citep{kendall1984, dryden2016statistical}.  Yet the object of scientific interest is often the whole outline: what the specimens share, how each one departs from it, and how uncertain our reconstruction of the boundary is when only few  points are observed on it. 

Shape spaces have a non-Euclidean geometry that affects the definition and
interpretation of statistical summaries \citep{Rao1996,Le2001,Dryden2014}. The standard Bayesian approach models landmark coordinates with a Gaussian
distribution in the configuration space and derives inference on shape from it,
with increasingly flexible dependence and regression structures
\citep{fontanella2019offset, dryden2021regression, gutierrez2019, di2024bayesian}.
These models describe the joint variability of the landmarks, but they do not specify a shared continuous boundary together with a stochastic model of individual geometric deformations. A second line of work treats closed curves as continuous objects, through multiscale point-cloud models \citep{gu2014},
parametrized curves \citep{gutierrez2020} or multiple-output Gaussian processes
\citep{LuoStrait2024}. 
Our setting sits between the two: the curves are observed at only $k$ corresponding points, and we want a continuous boundary together with an interpretable decomposition of the variability.

We propose a Bayesian hierarchical model that decomposes the variability of the curves into three components: a common latent boundary, smooth individual deformations and residual variation at the landmarks.
When the common boundary is star-shaped, it can be described by its radius as a periodic function of the angle \citep{bonhomme2014momocs}, and penalized splines provide a local and regularized representation of such a function \citep{eilers1996flexible, lang2004bayesian}. We represent the log-radius with periodic cubic B-splines \citep{kneib2019modular}, so that smoothness and symmetry are encouraged through the prior, and the angular positions of the landmarks are estimated jointly with the boundary.
%It decomposes their variability
%into three interpretable components: a common latent shape, smooth individual
%deformations, and residual variation at the landmarks.
% Recent Bayesian work has also considered the characterization of complex boundaries and uncertainty in their landmark representation, for instance in pathology images \citep{zhang2024bayesian}, and uncertainty in landmark locations has itself motivated specific inferential methods \citep{strait2019automatic}. 
%A covariance matrix
%for landmark coordinates may describe dependence, but it does not automatically
%distinguish local, smooth geometric bending from residual pointwise error.
%Intrinsic random fields, in particular, give a probabilistic account of spatially coherent deformation, while recent work on Procrustes analysis with deformations
%stresses the need for regularization and geometric constraints when alignment and
%deformation are estimated jointly \citep{bai2022procrustes}.
For the individual deformations, Thin-plate splines (Tps) provide a classical description of smooth changes between landmark configurations through a bending-energy criterion \citep{bookstein2002principal}, and their connections with image warping and stochastic modeling have long been studied \citep{mardia1993image,Mardia2006Intrinsic}. We model each deformation as a random displacement field of the plane with a bending-energy prior, represented through Tps, so that, unlike the common boundary, the individual contours need not be star-shaped. A recent work on Procrustes analysis with deformations
stresses the need for regularization and geometric constraints when alignment and
deformation are estimated jointly \citep{bai2022procrustes}.
The residual variation is described by a Gaussian component, independent across landmarks but allowing dependence between the two coordinate directions. Marginalizing the deformations yields an explicit covariance decomposition in which the smooth warping induces dependence among landmarks, whereas the residual component does not, and this gives the two variance components distinct geometric meanings. Translation, rotation and scale are integrated out following \citet{amongero2026bayesian}, based on the invariant-likelihood perspective of \citet{wijsman1990invariant}, so that inference is invariant to the position, orientation and size of each outline. Although absolute size is eliminated from shape inference, identifiable relative size contrasts can still be examined when scientifically relevant.
Since inference is invariant to similarity transformations, the common boundary is identified only up to its position, orientation and size, and the angles and the spline coefficients are not identified individually, because they enter the likelihood only through the landmarks of the common boundary. We therefore leave the sampler unconstrained and map each posterior draw to a canonical representative after sampling \citep{di2024bayesian}. The model also has three restrictions: the common boundary is star-shaped, the uniform components of the individual deformations, such as stretching and shear, are not modeled, and the Tps deformations can generate self-intersections, which we discourage through the prior on the warping variance.
% We investigate the method through simulations based on symmetric and asymmetric reference contours, with different intensities of individual warping, to study the recovery of the common boundary, the separation of variance components, and invariance under similarity transformations

% . We then analyze outline landmarks from juvenile and adult specimens of four \emph{Diplodus} species \citep{colangelo2019developmental}, followed by an illustration using European beech leaves collected under different experimental growing conditions \citep{Paligi2024}. These applications are intended to demonstrate how inference on a continuous shared boundary and spatially structured morphological variation complements established landmark-based analyses. 

The remainder of the paper is organized as follows. Section~\ref{sec:model} introduces the model, and Section~\ref{sec:priors} describes the prior specification, the regularization of the shared boundary and the sampling algorithm. Section~\ref{sec:Simulation} studies the recovery of the shared boundary and of the variance components through simulations based on symmetric and asymmetric reference contours, under different intensities of individual warping. Section~\ref{sec:Application} analyzes the outlines of juvenile and adult specimens of four \emph{Diplodus} species \citep{colangelo2019developmental} and on the shapes of European beech leaves grown under different experimental conditions \citep{Paligi2024}, and Section~\ref{sec:discussion} discusses limitations and possible extensions. The appendices give the details of the spline representation (Appendix~\ref{app:spline}) and of the warping prior (Appendix~\ref{App:Warping}), the identification of the parameters (Appendix~\ref{app:Identification}) and the pseudo code for the Monte Carlo Markov Chain (MCMC) algorithm (Appendix \ref{app:MCMC}), additional results of the simulation study (Appendix~\ref{app:sim}), together with a further illustration  on fossil trilobite outlines (Appendix~\ref{sec:applications}).

% The remainder of the paper presents the model, the priors, identification and posterior summaries, the simulation study, and the applications, before discussing limitations and possible extensions.

\section{Model Formulation}\label{sec:model}

Let us suppose that we have a set of $n$ planar objects of the same kind, whose outlines are simple closed curves (Jordan curves) $\mathcal{C}_i \subset \mathbb{R}^2$, $i = 1, \dots, n$, such as the outlines of the fish, leaves and trilobites analyzed in Section~\ref{sec:Application} and Appendix~\ref{sec:Trilobites}. The curves are not observed as continuous objects, and for each $\mathcal{C}_i$ we observe a finite, and typically small, set of $k$ points, $\mathbf{x}_{i,1}, \dots, \mathbf{x}_{i,k} \in \mathcal{C}_i$, which we collect in the configuration matrix $\mathbf{X}_i = (\mathbf{x}_{i,1}, \dots, \mathbf{x}_{i,k})^\top \in \mathbb{R}^{k \times 2}$. Without loss of generality, we assume that the points are ordered anticlockwise starting from a selected one. We further assume that the points correspond across objects, that is, $\mathbf{x}_{i,h}$ and $\mathbf{x}_{i',h}$ represent the same point on $\mathcal{C}_i$ and $\mathcal{C}_{i'}$, for every $h = 1, \dots, k$, and that all the curves $\mathcal{C}_i$ originate from a common latent closed curve. The differences across observations are modeled as arising from two sources of variability: a structured one, given by a smooth deformation of the plane that maps the latent curve onto $\mathcal{C}_i$, and an unstructured one, which cannot be explained by such a deformation, e.g., the error in recording the points.

To formalize these assumptions, suppose   that all the configurations are recorded in a common reference frame, and let $\mathbf{Y}_i \in \mathbb{R}^{k \times 2}$ be the configuration of the $i$-th curve in this frame. We assume
\begin{equation}\label{eq:measurement_error}
    \mathbf{Y}_i \mid \boldsymbol{\mu}_i, \boldsymbol{\Sigma} \sim \mathcal{MN}_{k \times 2}(\boldsymbol{\mu}_i, \mathbf{I}_k, \boldsymbol{\Sigma}), \qquad \boldsymbol{\mu}_i = \boldsymbol{\eta} + \mathbf{w}_i,
\end{equation}
where $\mathcal{MN}_{k \times 2}$ denotes the matrix normal distribution, whose three arguments are the mean, the among-row covariance and the among-column covariance. The three components correspond to the assumptions above: $\boldsymbol{\eta} \in \mathbb{R}^{k \times 2}$ is the latent curve evaluated at the $k$ points (Section~\ref{sec:shared-mean}), $\mathbf{w}_i \in \mathbb{R}^{k \times 2}$ is the displacement of these points produced by the smooth deformation of the plane (Section~\ref{sec:warping}), and $\boldsymbol{\Sigma}$ is the $2 \times 2$ covariance of the unstructured component, independent across points (Section~\ref{sec:variance}).
%\subsection{Invariance to similarity transformations} \label{subsec:gf}
However, the configurations are not recorded in a common reference frame: the position, orientation and size of $\mathbf{X}_i$ depend only on the way the object has been recorded, and they carry no information about its shape. Inference should therefore not change if $\mathbf{X}_i$ is replaced by a translated, rotated or rescaled copy of itself.

Let $\mathcal{G}$ be the group of similarity transformations of the plane. An element $g = (\alpha, \lambda, \mathbf{t}) \in \mathcal{G}$, with scale $\alpha > 0$, rotation angle $\lambda \in [0, 2\pi)$ and translation $\mathbf{t} \in \mathbb{R}^2$, acts on a configuration as $g \cdot \mathbf{X} = \alpha \mathbf{X} \mathbf{R}(\lambda) + \mathbf{1}_k \mathbf{t}^\top$, where $\mathbf{R}(\lambda) = \begin{pmatrix} \cos(\lambda) & -\sin(\lambda) \\ \sin(\lambda) & \cos(\lambda) \end{pmatrix}$ is the rotation matrix of angle $\lambda$ and $\mathbf{1}_k$ is the $k$-dimensional vector of ones. Following \citet{amongero2026bayesian}, we obtain invariant inference by modeling each observed configuration as a similarity transformation of the configuration in the common frame, $\mathbf{X}_i = g_i \cdot \mathbf{Y}_i$, with $g_i = (\alpha_i, \lambda_i, \mathbf{t}_i)$, so that, from \eqref{eq:measurement_error},
\begin{equation}\label{eq:likelihood}
    \mathbf{X}_i \mid \alpha_i, \lambda_i, \mathbf{t}_i, \boldsymbol{\mu}_{i}, \boldsymbol{\Sigma} \sim \mathcal{MN}_{k \times 2}\left(\alpha_i \boldsymbol{\mu}_i \mathbf{R}(\lambda_i) + \mathbf{1}_k \mathbf{t}_i^\top, \mathbf{I}_k, \alpha_i^2 \mathbf{R}(\lambda_i)^\top \boldsymbol{\Sigma} \mathbf{R}(\lambda_i)\right),
\end{equation}
and the likelihood of $\mathbf{X}_i$ is obtained by integrating $g_i$ out with respect to the right Haar measure of $\mathcal{G}$,
\begin{equation}
    d\nu(g_i) = \frac{1}{\alpha_i}\, d\alpha_i \, \frac{d\lambda_i}{2\pi} \, d\mathbf{t}_i ,
\end{equation}
which acts as a prior on $g_i$, with constant density on $\lambda_i$ and $\mathbf{t}_i$, and proportional to $\alpha_i^{-1}$ on the size. By a result of \citet{wijsman1990invariant}, the resulting likelihood depends on $\mathbf{X}_i$ only through its equivalence class $\{g \cdot \mathbf{X}_i : g \in \mathcal{G}\}$, so that the inference does not depend on the reference frame in which each object was recorded. Note that $\mathbf{Y}_i$ is a latent configuration and not the result of aligning the observed data: the configurations obtained by registering the $\mathbf{X}_i$ to a common frame are not Gaussian, and their distribution is the one induced on the equivalence classes by integrating out $g_i$. The measure $\nu$ is improper on size and location, but the posterior is proper as long as the priors on the other parameters are proper \citep{amongero2026bayesian}. 
%In practice, the $g_i$ are sampled together with the other parameters, with $\nu$ as their prior.

\subsection{The shared mean} \label{sec:shared-mean}

The parameter $\boldsymbol{\eta}$ is the latent shared shape, and we require it to be the evaluation of a latent closed curve $\mathcal{V}$ at the points that correspond to those recorded on the curves $\mathcal{C}_i$. Let $v$ be the total length of $\mathcal{V}$ and pick a point of $\mathcal{V}$ as the starting point; we denote by $\mathbf{V}(s) \in \mathbb{R}^2$, with $s \in [0, v)$, the point of the curve at distance $s$ from the start, moving along the curve in the same direction used to record the points of the curves $\mathcal{C}_i$. Hence, there exist $0 \leq s_1 < s_2 < \dots < s_k < v$ such that the $h$-th row of $\boldsymbol{\eta}$ is $\mathbf{V}(s_h)^\top$, for $h = 1, \dots, k$.

To describe this closed curve, we express the points it visits in polar coordinates,
\begin{equation}
    \mathbf{V}(s) = r(s) \big(\cos(\theta(s)), \sin(\theta(s))\big)^\top, \qquad s \in [0, v),
\end{equation} 
where $\theta(s)$ is the angle and $r(s) > 0$ is the distance from the origin of the point at distance $s$ from the start. The two functions $\theta(s)$ and $r(s)$ describe the curve completely. In general, they can be complicated: the same angle can be visited more than once, when a ray leaving the origin crosses the curve in more than one point. We assume that this does not happen, that is, that every ray leaving the origin crosses $\mathcal{V}$ exactly once, which means that $\mathcal{V}$ is the boundary of a region that is star-shaped with respect to the origin \citep{hansen2020starshaped}. In more detail, a set $S \subseteq \mathbb{R}^2$ is \emph{star-shaped} with respect to a point $\mathbf{z}_0 \in S$ if, for every $\mathbf{z} \in S$, the line segment joining $\mathbf{z}_0$ and $\mathbf{z}$ lies entirely in $S$. Convex sets are star-shaped with respect to \emph{every} point in $S$, but the converse does not hold, since many non-convex sets (e.g.\ a five-pointed star) are star-shaped with respect to a suitable interior point. Our assumption is slightly stronger, since it also excludes boundaries that contain a segment of a ray leaving $\mathbf{z}_0$. Since the location of $\boldsymbol{\eta}$ is absorbed by the translations $\mathbf{t}_i$ (Appendix~\ref{app:Identification}), this is not a constraint on the position of the origin, and it is enough that the region is star-shaped with respect to one of its interior points, which we take as the origin. Under this assumption, if the curve is traveled anticlockwise, $\theta(s)$ is strictly increasing and covers one full turn as $s$ goes from $0$ to $v$, and the radius depends on $s$ only through the angle, that is, $r(s) = \rho(\theta(s))$ for a function $\rho : [0, 2\pi) \rightarrow (0, \infty)$, which is periodic since the curve is closed. The latent curve is then completely described by $\rho$, while the angles $\theta_h = \theta(s_h)$ give the positions of the $k$ points on it, and the rows of $\boldsymbol{\eta}$ are
\begin{equation}
    \boldsymbol{\eta}_h = \rho(\theta_h) \big(\cos(\theta_h), \sin(\theta_h)\big), \qquad h = 1, \dots, k,
\end{equation}
with $0 \leq \theta_1 < \theta_2 < \dots < \theta_k < 2\pi$ after choosing the origin of the angles. Since the positions $s_h$ of the points on $\mathcal{V}$ are unknown, the angles $\theta_h$ are unknown too and are parameters of the model.

To model $\rho$ nonparametrically while ensuring $\rho(\theta) > 0$, we express the log-radius as a smooth periodic function using cubic B-splines \citep{eilers1996flexible}: 
\begin{equation}\label{eq_lograd}
    \log(\rho(\theta)) = \zeta(\theta) = \sum_{j=1}^{J} B_j(\theta) \beta_j = \mathbf{b}(\theta)^\top \boldsymbol{\beta}, \qquad \theta \in [0, 2\pi), 
\end{equation}
where $\mathbf{b}(\theta) = (B_1(\theta), \dots, B_J(\theta))^\top$ collects the $J$ cubic B-spline basis functions, defined on equispaced knots over $[0, 2\pi)$, and $\boldsymbol{\beta} = (\beta_1, \dots, \beta_J)^\top$ is the vector of coefficients. Since $\mathcal{V}$ is assumed to be a smooth closed curve, $\zeta$ must satisfy $\zeta(0) = \zeta(2\pi)$, $\zeta'(0) = \zeta'(2\pi)$ and $\zeta''(0) = \zeta''(2\pi)$, which we ensure through linear constraints on $\boldsymbol{\beta}$, so that the spline is periodic. Hence, $\rho(\theta_h) = \exp\big(\mathbf{b}(\theta_h)^\top \boldsymbol{\beta}\big)$, and $\boldsymbol{\eta}$ is determined by the angles $\theta_1, \dots, \theta_k$ and by the spline coefficients $\boldsymbol{\beta}$.  Finally, since landmarks correspond across curves, the data inform $\zeta$ only at the $k$ landmark angles: additional individuals sharpen the estimate of the common landmark configuration, but do not provide new angular locations at which $\zeta$ is observed. This motivates choosing $J$ of the same order as $k$. A smaller basis may fail to capture local features, whereas a much larger one cannot improve the reconstruction between landmarks.

% \textcolor{red}{[TO DO: state how $J$ is chosen (of the order of $k$, see Section~\ref{sec:discussion}).]}

\subsection{The warping} \label{sec:warping}
\begin{figure}[t]
    \centering
    \includegraphics[scale = 0.55]{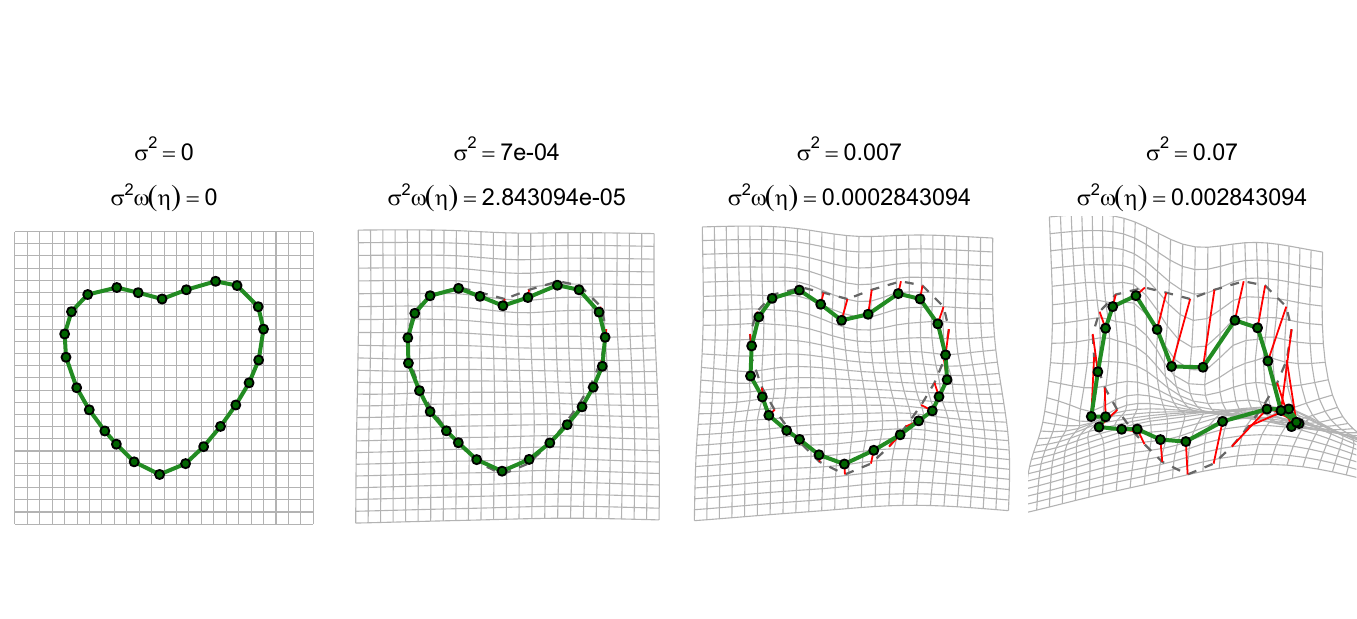}
    \caption{Effect of the warping variance $\sigma^2$ on the latent shape $\boldsymbol{\eta}$, from $\sigma^2 = 0$ (no warping) to $\sigma^2 = 0.3$. The dashed line is $\boldsymbol{\eta}$, the green line is the warped shape $\boldsymbol{\eta} + \mathbf{S}(\boldsymbol{\eta})\mathbf{W}_i$, and the red segments are the displacements of the landmarks. Each panel reports $\sigma^2$ and $\sigma^2\omega(\boldsymbol{\eta})$.}
    \label{fig:warp}
\end{figure}
The structured part of the variability across observations is described as a smooth deformation of the plane that maps the latent curve onto each $\mathcal{C}_i$. The deformation is also used to relax the assumption of Section~\ref{sec:shared-mean}, since a deformed star-shaped curve does not need to be star-shaped anymore.%, while the mean configuration $\boldsymbol{\eta}$ is still the measurement of a star-shaped curve, because the deformations have zero mean.

Let $\Phi_i : \mathbb{R}^2 \rightarrow \mathbb{R}^2$ be a warping function of the plane associated with the $i$-th configuration, and let $\mathbf{d}_i(\mathbf{z}) = \Phi_i(\mathbf{z}) - \mathbf{z}$, $\mathbf{z} \in \mathbb{R}^2$, be the corresponding displacement field. The warped curve $\Phi_i(\mathbf{V}(s))$, $s \in [0, v)$, is again closed, and evaluating it at $s_1, \dots, s_k$ gives the rows $\Phi_i(\boldsymbol{\eta}_h)^\top$ of $\boldsymbol{\mu}_i$. The term $\mathbf{w}_i$ in \eqref{eq:measurement_error} is therefore the displacement field evaluated at the points of the latent curve,
\begin{equation}\label{eq:warping}
    \mathbf{w}_i = \big(\mathbf{d}_i(\boldsymbol{\eta}_1), \dots, \mathbf{d}_i(\boldsymbol{\eta}_k)\big)^\top \in \mathbb{R}^{k \times 2}.
\end{equation}

A valid warping should be smooth \citep{dryden2016statistical}, and a classical measure of how much a deformation bends the plane is the bending energy
% \textcolor{red}{here we have a problem because x is the data, but also the coordinates, I think it is better to call the data Z. Also I'm not sure we can write the total bending energy in d and not in $\Psi$, but i guess is the same, since the other part is a constant }
\begin{equation}\label{eq:bending_energy}
    \mathcal{J}(\mathbf{d}_i) = \sum_{j=1}^{2} \iint_{\mathbb{R}^2}
    \left[ \left(\frac{\partial^2 d_{i,j}}{\partial z_1^2}\right)^2
    + 2\left(\frac{\partial^2 d_{i,j}}{\partial z_1 \partial z_2}\right)^2
    + \left(\frac{\partial^2 d_{i,j}}{\partial z_2^2}\right)^2 \right] dz_1\, dz_2,
\end{equation}
where $d_{i,1}$ and $d_{i,2}$ are the two components of $\mathbf{d}_i$; $\mathcal{J}(\mathbf{d}_i)$ is zero if and only if $\mathbf{d}_i$ is affine. 
We use the bending energy to define the prior on the continuous displacement field, and we assume that $d_{i,1}$ and $d_{i,2}$ are independent intrinsic Gaussian random fields on $\mathbb{R}^2$ with density formally proportional to $\exp\{-\mathcal{J}(\mathbf{d}_i)/(2\sigma^2)\}$. This corresponds to a generalized covariance function proportional to $\kappa(\mathbf{h}) = \|\mathbf{h}\|^2 \log\|\mathbf{h}\|$, with the constant absorbed into $\sigma^2$ and with affine functions in its null space \citep{duchon1976fonctions, meinguet1979multivariate, wahba1990spline, kent1994link}; details are given in Appendix~\ref{App:Warping_coeff}. The warpings of different configurations are assumed conditionally independent given $\boldsymbol{\eta}$ and $\sigma^2$.
Since the bending energy is zero on affine maps, this prior carries no information on the affine part of $\mathbf{d}_i$, and we exclude it. Its similarity part is already accounted for by $g_i$, while the remaining two uniform components are not modeled, since an affine map sends a star-shaped region into a star-shaped region, so that they are not needed to relax the assumption of Section~\ref{sec:shared-mean}, and since the bending energy is zero on them, so that they would require a separate proper prior to be identified jointly with $\boldsymbol{\eta}$. Differences among the observations along them are treated as residual variation that inflates $\boldsymbol{\Sigma}$.

%The likelihood depends on $\mathbf{d}_i$ only through $\mathbf{w}_i$. 
We represent the displacement field as a Tps \citep{duchon1977splines, bookstein2002principal},
\begin{equation}
    \mathbf{d}_i(\mathbf{z}) = \sum_{h=1}^{k} \kappa(\mathbf{z} - \boldsymbol{\eta}_h)\, \mathbf{W}_{i,h}^\top,
\end{equation}
where $\mathbf{W}_i \in \mathbb{R}^{k \times 2}$, with rows $\mathbf{W}_{i,h}$, satisfies $\mathbf{1}_k^\top \mathbf{W}_i = \mathbf{0}$ and $\boldsymbol{\eta}^\top \mathbf{W}_i = \mathbf{0}$, so that $\mathbf{d}_i$ has no affine part. At the points of the latent curve,
\begin{equation}
    \mathbf{w}_i = \mathbf{S}(\boldsymbol{\eta}) \mathbf{W}_i, \qquad \mathbf{W}_i = \mathbf{D}(\boldsymbol{\eta}) \boldsymbol{\psi}_i,
\end{equation}
where $\mathbf{S}(\boldsymbol{\eta}) \in \mathbb{R}^{k \times k}$ has entries $\kappa(\boldsymbol{\eta}_h - \boldsymbol{\eta}_l)$ and $\mathbf{D}(\boldsymbol{\eta}) \in \mathbb{R}^{k \times (k-3)}$ is an orthonormal basis of the null space of $(\mathbf{1}_k, \boldsymbol{\eta})^\top$, so that the constraints on $\mathbf{W}_i$ hold for any $\boldsymbol{\psi}_i \in \mathbb{R}^{(k-3) \times 2}$. The prior on the field induces exactly
\begin{equation}\label{eq:psi-prior-main}
    \boldsymbol{\psi}_i \mid \boldsymbol{\eta}, \sigma^2 \sim \mathcal{MN}_{(k-3) \times 2}\left(\mathbf{0}, \sigma^2 \left(\mathbf{D}(\boldsymbol{\eta})^\top \mathbf{S}(\boldsymbol{\eta}) \mathbf{D}(\boldsymbol{\eta})\right)^{-1}, \mathbf{I}_2\right).
\end{equation}
Moreover, given $\mathbf{w}_i$, the Tps is the conditional expectation of the field at any other point of the plane \citep{kent1994link}, and it is used to draw the warped curves.

Since $\boldsymbol{\eta}$ depends on the angles $\theta_h$ and on the spline coefficients, $\mathbf{S}(\boldsymbol{\eta})$ and $\mathbf{D}(\boldsymbol{\eta})$ change with them, so that the prior on the warping depends on the template. The kernel is not scale invariant, but the prior on $\mathbf{w}_i$ is scale-equivariant up to a translation, which is absorbed by $\mathbf{t}_i$ (Appendix~\ref{App:scale}). Finally, the Tps does not guarantee that $\Phi_i$ is injective, and for large values of $\sigma^2$ the warping can fold the plane, and the warped curve can intersect itself (Figure~\ref{fig:warp}). For this reason, the prior on $\sigma^2$ is chosen to favor small values (Section~\ref{sec:priors}).

\subsection{The covariance structure}\label{sec:variance}
Marginalizing the warping coefficients shows how the two sources of variability described at the beginning of Section~\ref{sec:model} combine. Writing $\mathrm{vec}(\cdot)$ for the operator that stacks the columns of a matrix one below the other,  the model in \eqref{eq:likelihood} can be written as
\begin{equation}
\mathrm{vec}(\mathbf{X}_i)=\mathrm{vec}\bigl(\alpha_i\boldsymbol{\eta}\mathbf{R}(\lambda_i)+\mathbf{1}_k\mathbf{t}_i^\top\bigr)
+\alpha_i\bigl(\mathbf{R}(\lambda_i)^\top\otimes\mathbf{S}(\boldsymbol{\eta})\mathbf{D}(\boldsymbol{\eta})\bigr)\mathrm{vec}(\boldsymbol{\psi}_i)
+\mathrm{vec}(\mathbf{E}_i),
\end{equation}
with $\mathrm{vec}(\mathbf{E}_i)\sim\mathcal{N}_{2k}\bigl(\mathbf{0},\,\alpha_i^2\mathbf{R}(\lambda_i)^\top\boldsymbol{\Sigma}\mathbf{R}(\lambda_i)\otimes\mathbf{I}_k\bigr)$.
Since $\boldsymbol{\psi}_i$ is Gaussian \eqref{eq:psi-prior-main}, it can be integrated out in closed form, which gives
\begin{equation}\label{eq:marginal_model222}
\mathrm{vec}(\mathbf{X}_i)\mid\alpha_i,\lambda_i,\mathbf{t}_i,\boldsymbol\eta,\sigma^2,\boldsymbol\Sigma\sim
\mathcal{N}_{2k}\Bigl(\boldsymbol{m}_{i},
\alpha_i^2\bigl[\mathbf{R}(\lambda_i)^\top\boldsymbol\Sigma\mathbf{R}(\lambda_i)\otimes\mathbf{I}_k+\sigma^2\,\mathbf{I}_2\otimes\boldsymbol\Omega(\boldsymbol\eta)\bigr]\Bigr),
\end{equation}
with $\boldsymbol{m}_{i} = \mathrm{vec}\bigl(\alpha_i\boldsymbol\eta\mathbf{R}(\lambda_i)+\mathbf{1}_k\mathbf{t}_i^\top\bigr)$ and
$\boldsymbol\Omega(\boldsymbol\eta)=\mathbf{S}(\boldsymbol\eta)\mathbf{D}(\boldsymbol\eta)\bigl(\mathbf{D}(\boldsymbol\eta)^\top\mathbf{S}(\boldsymbol\eta)\mathbf{D}(\boldsymbol\eta)\bigr)^{-1}\mathbf{D}(\boldsymbol\eta)^\top\mathbf{S}(\boldsymbol\eta)$.

Since the warping has zero mean, $\mathbb{E}(\mathbf{X}_i \mid g_i, \boldsymbol\eta) = g_i \cdot \boldsymbol\eta$, so that $\boldsymbol\eta$ is the mean configuration of the population, expressed in the reference frame of each unit through $g_i$. Conditionally on the parameters, the configurations of different units are independent, whereas the points of the same unit are dependent, see \eqref{eq:marginal_model222}. This covariance is the sum of two terms with complementary structures, one for each source of variability.
The warping term $\sigma^2\mathbf{I}_2\otimes\boldsymbol\Omega(\boldsymbol\eta)$ is structured across points. The matrix $\sigma^2\boldsymbol\Omega(\boldsymbol\eta)$ is the covariance of each coordinate of the displacements $\mathbf{w}_i$ induced by the bending energy, so that points that are close are displaced coherently. Closeness is measured in the plane, since $\boldsymbol\Omega(\boldsymbol\eta)$ is built from the distances between the rows of $\boldsymbol\eta$, and not along the curve, so that two points that are far apart along the curve but close in the plane, for instance on the two sides of a narrow part of the outline, have correlated displacements. The matrix $\boldsymbol\Omega(\boldsymbol\eta)$ has rank $k-3$, and the displacements lie in the column space of $\mathbf{S}(\boldsymbol\eta)\mathbf{D}(\boldsymbol\eta)$, which contains no affine displacement (Section~\ref{sec:warping}). The term is also isotropic across the two coordinates, which makes the prior on the warping invariant to rotations of the template (Appendix~\ref{app:Identification}).
The error term $\mathbf{R}(\lambda_i)^\top\boldsymbol\Sigma\mathbf{R}(\lambda_i)\otimes\mathbf{I}_k$ is independent across points, and it is unstructured across coordinates through the free $2\times2$ matrix $\boldsymbol\Sigma$. It describes the variability that has no spatial structure. Since it is defined in the common reference frame of $\mathbf{Y}_i$, it is rotated and rescaled together with the configuration. This is the role of a nugget effect in geostatistics \citep{matheron1963principles}, since the configuration is the evaluation at $k$ locations of a continuous field, the displacement field of Section~\ref{sec:warping}, observed with a white-noise component. Unlike the classical nugget, $\boldsymbol\Sigma$ is a $2\times2$ matrix, so that it allows for different variances, and for a correlation, between the two coordinates of a point.

% \textcolor{red}{Here should be a discussion on the reason why we have $\boldsymbol{\Sigma}$. The point we have to make is that we can actually marginalized over the latent displacement and hence there is a full dependence across observations and  $\boldsymbol{\Sigma}$ acts as a nugget effect, or pure error effect} 

%\section{Regularization}
% \textcolor{red}{Here we should talk about the regularization of the splines (below there is the text copied from the previous version, and also the discussion on the variance of the splines)}

\section{Priors and regularization} \label{sec:priors}

The parameters of the model are the spline coefficients $\boldsymbol{\beta}$, the smoothing variances $\tau^2_1$ and $\tau^2_2$, the angles $\theta_1,\dots,\theta_k$, the warping variance $\sigma^2$ and the covariance $\boldsymbol{\Sigma}$, while the latent quantities $g_i$ and $\boldsymbol{\psi}_i$ are integrated out of the model (Section~\ref{sec:model}). We first describe the priors on the parameters that define the shared boundary, and then those on the two variance components.

To regularize towards realistic geometric features on the latent shape, we introduce quadratic penalties on the coefficient vector $\boldsymbol{\beta}$ of the latent shape function $\zeta(\theta) = \mathbf{b}(\theta)^\top \boldsymbol{\beta}$. Smoothness discourages spurious oscillations in the estimated shape, while approximate bilateral symmetry reflects a common structural feature of many biological shapes. We encourage these properties through soft penalties, allowing the data to support local detail and departures from symmetry.

We define the prior for $\boldsymbol{\beta}$ as a rank-deficient multivariate Gaussian with unnormalized log density
$$
\log p(\boldsymbol{\beta} \mid \tau^2_1, \tau^2_2) = \frac{1}{2} \log \operatorname{pdet}\bigl[\mathbf{P}(\tau^2_1, \tau^2_2)\bigr] - \frac{1}{2}\boldsymbol{\beta}^\top \mathbf{P}(\tau^2_1, \tau^2_2) \boldsymbol{\beta} + \text{const},
$$
where $\mathbf{P}(\tau^2_1, \tau^2_2)$ is a rank deficient precision matrix depending on two positive parameters, and
 $\operatorname{pdet}(\mathbf{P}(\tau^2_1, \tau^2_2))$ denotes the pseudo-determinant of $\mathbf{P}$, obtained as the product of its positive eigenvalues. The precision matrix is
$$
\mathbf{P}(\tau^2_1, \tau^2_2) = \frac{1}{\tau^2_1} \mathbf{K}_1 + \frac{1}{\tau^2_2} \mathbf{K}_2,
$$
where the penalty matrices $\mathbf{K}_1$ and $\mathbf{K}_2$ encode smoothness and symmetry, respectively, and $\tau^2_1$ and $\tau^2_2$ control the strength of the two penalties, with $\tau^2_1 \to 0$ or $\tau^2_2 \to 0$ implying maximum penalization of departures from the corresponding property.

For smoothness, we penalize second-order differences of adjacent spline coefficients \citep{eilers1996flexible, lang2004bayesian}, which approximates a penalty on the integrated squared second derivative $\int_0^{2\pi} [\zeta''(\theta)]^2 d\theta$ and shrinks $\zeta$ towards a smooth function. We set $\mathbf{K}_1 = \boldsymbol{\Delta}_2^\top \boldsymbol{\Delta}_2$, where $\boldsymbol{\Delta}_2$ is the $(J-2) \times J$ second-order difference matrix, so that $\mathbf{K}_1$ has rank $J-2$.
For symmetry, we shrink the coefficients towards equality at mirrored positions, $\beta_j = \beta_{J-j+1}$ for $j = 1, \dots, J$, which corresponds to a log-radius symmetric with respect to the axis $\theta = 0$. We set $\mathbf{K}_2 = \mathbf{I}_J - \boldsymbol{\Pi}_J$, where $\boldsymbol{\Pi}_J$ is the anti-diagonal reflection matrix, with $(\boldsymbol{\Pi}_J)_{ij} = 1$ if $i + j = J + 1$ and $0$ otherwise, so that $\mathbf{K}_2$ has rank $\lfloor J/2 \rfloor$.

Since $\mathbf{K}_1$ and $\mathbf{K}_2$ are singular, so is $\mathbf{P}(\tau^2_1, \tau^2_2)$, and its null space contains only the constant vectors. The prior can be simplified by assuming a single variance parameter $\tau^2 = \tau^2_1 = \tau^2_2$ that governs both penalties jointly. Nevertheless, in both Section~\ref{sec:Simulation} and Section~\ref{sec:Application} we adopt the two-variance specification, which is more flexible because it allows the degree of smoothness and the degree of symmetry to be learned separately from the data.
% \textcolor{red}{[TO DO: state which version (two variances or a single $\tau^2$) is used in the simulations and in the applications.]}
The coefficients must also satisfy the linear constraints of Section~\ref{sec:shared-mean}, that is, three constraints ensuring $\zeta(0) = \zeta(2\pi)$, $\zeta'(0) = \zeta'(2\pi)$ and $\zeta''(0) = \zeta''(2\pi)$, and a sum-to-zero constraint, which removes the constant of $\zeta$, that is, the logarithm of the scale of $\boldsymbol{\eta}$, absorbed by the sizes $\alpha_i$. Following \citet{kneib2019modular}, we construct a matrix $\mathbf{C} \in \mathbb{R}^{J \times (J-4)}$ whose columns span the subspace of the coefficient vectors that satisfy the constraints, so that $\boldsymbol{\beta} = \mathbf{C}\boldsymbol{\gamma}$ satisfies them for every $\boldsymbol{\gamma} \in \mathbb{R}^{J-4}$ (Appendix~\ref{App:subspace}) with
$$
\boldsymbol{\gamma} \mid \tau^2_1, \tau^2_2 \sim \mathcal{N}_{J-4}\bigl(\mathbf{0}, (\mathbf{C}^\top \mathbf{P}(\tau^2_1, \tau^2_2)\mathbf{C})^{-1}\bigr),
$$
which is proper, because the sum-to-zero constraint removes the only direction in the null space of $\mathbf{P}(\tau^2_1, \tau^2_2)$.
% \subsection{Angles $\theta_1, \dots, \theta_k$} \label{sec:prior-angles}\textcolor{red}{GIAN: I do not understand this section. Why we describe the prior on $\theta$ but not the other parameters? I think we should remove it or create a section with the prior and a schematic description of the MCMC.}
For the smoothing variances, several priors have been proposed in the penalized-spline literature \citep{gelman2006prior, jullion2007robust, ventrucci2016penalized}, and the choice is less settled than for the other components. We adopt independent $\mathcal{IG}(a_\tau, b_\tau)$ priors for $\tau^{2}_{1}$ and $\tau^{2}_{2}$, where $\mathcal{IG}(a,b)$ denotes the inverse gamma distribution with shape $a$ and scale $b$. 

% \textcolor{red}{[TO DO: state whether the prior is on $\tau^2$ or on $\tau^2_1$ and $\tau^2_2$ independently.]}

The angles must satisfy $0\le\theta_1<\theta_2<\dots<\theta_k<2\pi$ (Section~\ref{sec:shared-mean}), and we encode this ordering through the normalized angular gaps
\begin{equation*}
\delta_1=\frac{\theta_1}{2\pi},\quad
\delta_2=\frac{\theta_2-\theta_1}{2\pi},\quad\dots,\quad
\delta_k=\frac{\theta_k-\theta_{k-1}}{2\pi},\quad
\delta_{k+1}=\frac{2\pi-\theta_k}{2\pi},
\end{equation*}
which are positive and sum to one. We assign them a logistic-normal prior \citep{aitchison1982statistical}, obtained by taking $\boldsymbol{\phi} = (\phi_1, \dots, \phi_k)^\top \sim \mathcal{N}_k(\mathbf{m}_\phi, \boldsymbol{\Lambda}_\phi)$, setting $\phi_{k+1} = 0$ and letting $\delta_j = \exp(\phi_j)/\sum_{i=1}^{k+1}\exp(\phi_i)$ for $j = 1, \dots, k+1$ \citep[see][]{mastrantonio2019new}. Unlike the Dirichlet distribution, this prior allows for dependence between the gaps through $\boldsymbol{\Lambda}_\phi$. The angles are then recovered as $\theta_h=2\pi\sum_{j=1}^h\delta_j$.

The prior on the warping variance requires more care, since $\sigma^2$ has no absolute meaning on its own (Sections~\ref{sec:warping} and~\ref{sec:variance}). The covariance of each coordinate of the displacements $\mathbf{w}_i$ is $\sigma^2\boldsymbol{\Omega}(\boldsymbol{\eta})$ (Section~\ref{sec:variance}), so that the magnitude of the warping depends on $\sigma^2$ only through this product, and $\boldsymbol{\Omega}(\boldsymbol{\eta})$ changes with the geometry of the template. In addition, a large warping can fold the plane and make the warped curve intersect itself \citep{aberg2005image} (Figure \ref{fig:warp}), so the prior should discourage it. 
The diagonal elements of $\boldsymbol{\Omega}(\boldsymbol{\eta})$ differ across landmarks, and we summarize them by their median $\omega(\boldsymbol{\eta})$, so that $\sigma^2\omega(\boldsymbol{\eta})$ is the typical variance that the warping induces on a single coordinate of a landmark. We place the prior on this quantity, $\sigma^2\omega(\boldsymbol{\eta}) \sim \mathcal{IG}(a_\sigma, b_\sigma)$, which is equivalent to $\sigma^2 \mid \boldsymbol{\eta} \sim \mathcal{IG}(a_\sigma, b_\sigma/\omega(\boldsymbol{\eta}))$. Since $\sigma^2\omega(\boldsymbol{\eta})$ is a variance of the landmark coordinates, like the diagonal elements of $\boldsymbol{\Sigma}$, the hyperparameters of the two priors can be chosen on the same scale.

% Since $\boldsymbol{\Omega}(\boldsymbol{\eta})$ is a matrix, we summarize it by the median marginal variance across landmarks $\omega(\boldsymbol{\eta})$,
% so that $\sigma^2\omega(\boldsymbol{\eta})$ is the typical variance that the warping induces on a single coordinate of a landmark. We then set
% $\frac{\sigma^2}{\omega(\boldsymbol{\eta})} \sim \mathcal{IG}(a, b).$
% In this way the prior is expressed relative to the geometry of the template, and the same hyperparameters $(a,b)$ have the same meaning for templates of different size and shape. Usually, a is fixed to be equal to $10$ while $b = 1 \times 10^{-4}$ to actually discourage the warping.

% \subsection{Similarity Parameters and Measurement Error}
% \textcolor{red}{GIAN: These are not priors, and we already discussed in in section 2.1, where there is the measure $d\nu(g_i)$. Also, avoid to use small section such this one}
For the covariance $\boldsymbol{\Sigma}$ of the unstructured component we assume an inverse-Wishart distribution with $a_\Sigma$ degrees of freedom and scale matrix $b_\Sigma\mathbf{I}_2$.

Posterior samples are obtained with an MCMC algorithm. Given the other parameters, the full conditional distribution of the warping coefficients $\boldsymbol{\psi}_i$ is Gaussian, that of $\sigma^2$ is inverse gamma, and that of $\boldsymbol{\Sigma}$ is inverse Wishart, so these parameters are updated with Gibbs steps. The remaining parameters are updated with different algorithms. The spline coefficients $\boldsymbol{\gamma}$ and the angles parametrized via  $\boldsymbol{\phi}$ are updated with elliptical slice sampling \citep{murray2010elliptical}. The smoothing variances $\tau^{2}_{1}$ and $\tau^{2}_{2}$ are updated jointly with an adaptive Metropolis algorithm \citep{andrieu2008tutorial}, and the sizes $\alpha_i$ are updated with adaptive variance Metropolis steps. Finally, each $\lambda_i$ is updated jointly with $\mathbf{t}_i$ through a partially collapsed move \citep{van2015metropolis}, in order to take into account the geometry of the space. The pseudocode for the MCMC algorithm is presented in Appendix \ref{app:MCMC}.

\section{Simulation study}\label{sec:Simulation}
% \textcolor{red}{
% I know that this will be a little different, but it must have a "standard" structure
% \begin{itemize}
% \item How we simulate (with some pictures)
% \item  prior on the parameters and why they are chosen, iterations etc
% \item how we identify (in few word. It is enough to say that we reslace everything with the shared mean and a couple of equation to show how the parameters are transformed)
% \item results
% \end{itemize}
% This section should be small, not too long and if needed more results are in the appendix. But even results in the appendix should be discuissed here.
% }

\begin{figure}[t]
    \centering
    \includegraphics[scale = 0.78]{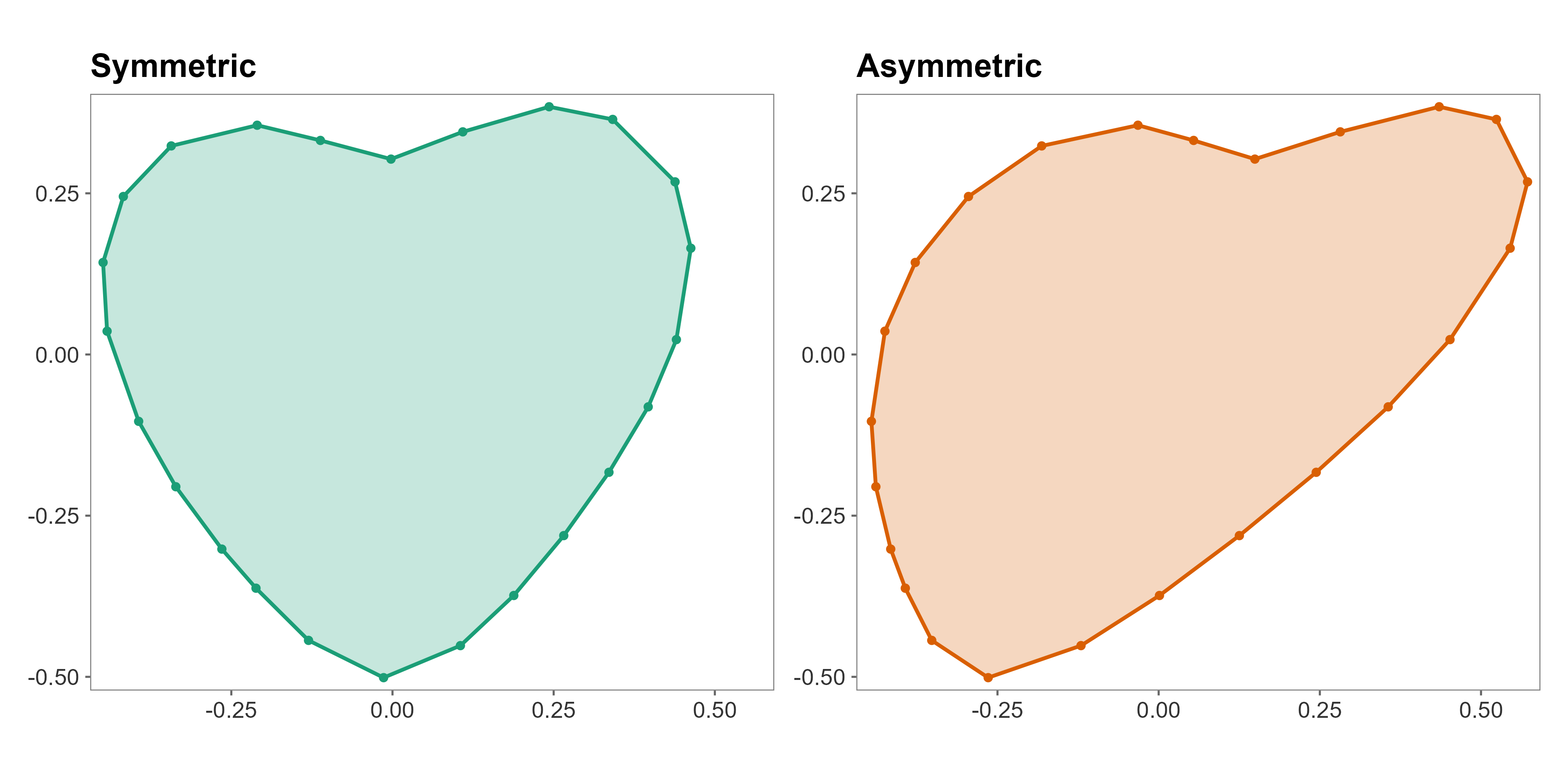}
    \caption{Mean shape configurations used in the simulation study. Left is the symmetric case, while right asymmetric case, obtained from the symmetric mean by the horizontal shear $x \mapsto x + 0.5\,y$.}
    \label{fig:sym_asym}
\end{figure}

\begin{figure}[t]
\centering
\includegraphics[width=\textwidth]{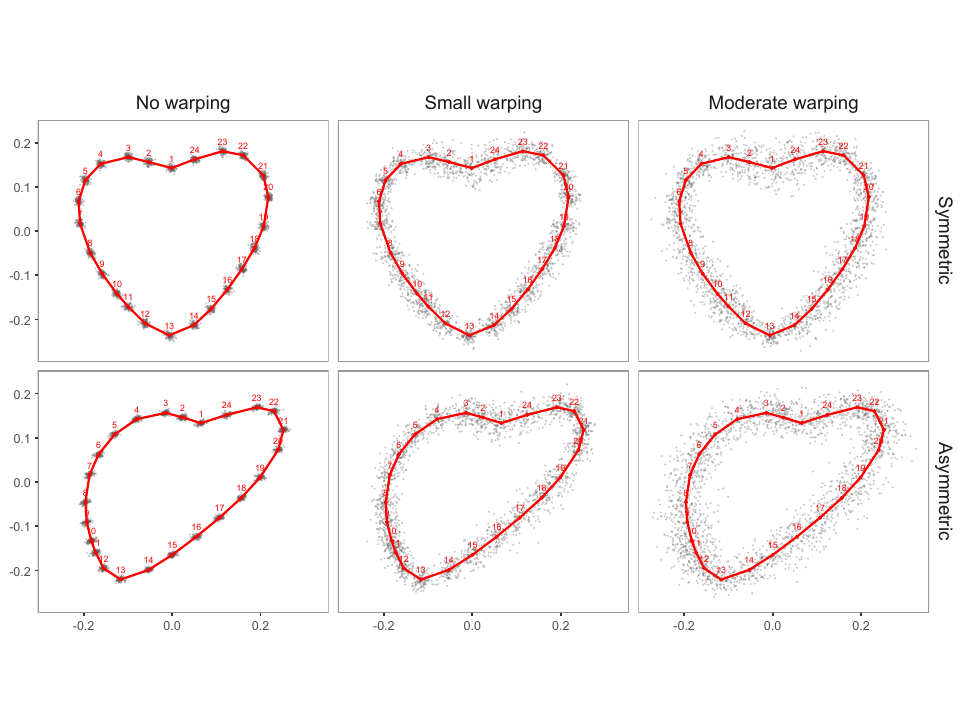}
\caption{Examples of simulated datasets, one randomly selected replicate per scenario. Thick red line represents the  true common boundary, with its landmarks, while grey points represent individual contours of the dataset. Rows: symmetric
and asymmetric reference contour; columns: increasing intensity of individual
warping.}
\label{fig:sim_examples}
\end{figure}

We assess the method on data simulated from known common boundaries, with increasing intensity of individual warping. As a reference configuration we use the \texttt{hearts} dataset from the \href{https://momx.github.io/Momocs/}{Momocs} package \citep{bonhomme2014momocs}, which contains handwritten hearts collected at the \href{https://www.ifpindia.org/}{French Institute of Pondicherry}. A generalized Procrustes analysis of these outlines yields a common mean shape, from which we select $k=24$ landmarks. Two of them are anatomical and shared across all specimens, namely the tip and the indentation of the heart-shaped outline, while the remaining $22$ are equally spaced along the contour, $11$ on each side of the two fixed points. We consider six scenarios, obtained by crossing two templates with three levels of warping. The symmetric template $\boldsymbol\eta^\ast_{s}$ is the Procrustes mean shape itself, while the
asymmetric one $\boldsymbol\eta^\ast_{a}$ is obtained by applying the horizontal shear $x\mapsto x+0.5\,y$ (Figure~\ref{fig:sym_asym}). Since the magnitude of a warping has no absolute meaning and must be defined relative to the geometry of the template, the warping variance is set in terms of the smallest distance $d_{\min}$ between consecutive landmarks, with $\sigma^2=0$ (no warping), $\sigma^2=d_{\min}/15$ (small warping) and $\sigma^2=d_{\min}/8$ (moderate warping), and with different values for the two templates. For the symmetric template $d_{\min}\approx0.0805$, so that $\sigma^2\approx5.4\times10^{-3}$ and $\sigma^2\approx1.01\times10^{-2}$ for the small and moderate levels, respectively. Since the prior on the warping is placed on $\sigma^2\omega(\boldsymbol\eta)$, the corresponding values of this quantity at the template are $\sigma^2\omega(\boldsymbol\eta^\ast_{s})\approx2.18\times10^{-4}$ and $4.09\times10^{-4}$.  For the asymmetric template $d_{\min}\approx0.0647$, which gives $\sigma^2\approx4.31\times10^{-3}$ and $8.10\times10^{-3}$, and $\sigma^2\omega(\boldsymbol\eta^\ast_{a})\approx 1.63\times10^{-4}$,and $3.06\times10^{-4}$ respectively.
% \textcolor{red}{[For Gian Mario: report the values of $\sigma^2$ and of $\sigma^2\omega(\boldsymbol\eta^\ast)$ for each template. Since $\sigma^2$ is dimensionless, it would be more coherent to define the
% levels through $\sigma^2\omega(\boldsymbol\eta)$, the quantity on which the prior is placed.]}
For each scenario we generate $20$ datasets of $n=100$ configurations, to each of which individual translation, rotation and scale are applied at random that are drawn independently across units, with $\lambda_i\sim\mathcal U(0,2\pi)$, $\alpha_i\sim\mathrm{Gamma}(3,2)$ (shape, rate) and $\mathbf t_i\sim\mathcal N(\mathbf 0,4\,\mathbf I_2)$. 
% \textcolor{red}{[For Gian Mario: is $\mathrm{Gamma}(3,2)$ parametrized by shape and rate or by shape and scale?]} 
The residual covariance $\boldsymbol\Sigma$ is drawn once for each dataset from an inverse-Wishart
distribution with $4$ degrees of freedom and scale matrix $5.2\times10^{-5}\begin{pmatrix}1&0.2\\0.2&1\end{pmatrix}$, which gives different levels of correlation between the two coordinates across datasets. Figure~\ref{fig:sim_examples} shows one simulated dataset per scenario after removing the similarity transformations, and larger warping variances give a larger variability around the common boundary. The corresponding observed configurations are shown in Figure~\ref{fig:sim_examples_bis}.
%\textcolor{red}{[For Gian Mario: please make the labels of the scenarios uniform across text, tables and figures, as no, small and moderate warping. Figures~\ref{fig:sim_examples} and~\ref{fig:sim_examples_bis} still use ``Little warp'' and ``Large warp'' and should be regenerated. Moreover, the two warping levels differ by a factor of about $1.9$ in variance, and the text should quantify them, for instance through the ratio between $\sigma^2\omega(\boldsymbol\eta^\ast)$ and the residual variance, so that the reader can judge how strong the warping is.]}

In all scenarios we use the same prior specification (Section~\ref{sec:priors}), without any scenario-specific tuning. The hyperparameters are set to $a_{\tau}=1$, $b_{\tau}=1\times10^{-5}$, $a_{\sigma}=10$ and $b_{\sigma}=1\times10^{-4}$, while the prior on $\boldsymbol\phi$ has mean $\mathbf m_{\boldsymbol\phi}=\mathbf 0$ and $\boldsymbol\Lambda_{\boldsymbol\phi}=\mathbf I$.
% \textcolor{red}{[TO DO: report the values of $a_\tau$, $b_\tau$, $a_\sigma$, $b_\sigma$, $a_\Sigma$, $b_\Sigma$, $\mathbf{m}_\phi$ and $\boldsymbol{\Lambda}_\phi$.]}
The log-radius of the shared boundary is represented with $J=23$ cubic B-spline basis functions. For each dataset we run two MCMC chains started from different initial values, each for $8\times10^5$ iterations, discarding the first $5\times10^5$ as burn-in and keeping one draw every $150$, which leaves $2000$ draws per chain. The computations were run on the Terastat $2.0$ infrastructure \citep{bompiani2020high}.
% Finally, we performed an invariance check, following (paper Gianluca e Maetina). For each dataset, we applied to every configuration a random translation, rotation and scaling, and we refitted the model to the transformed data using a single starting point.
% We therefore compared the posteriors of $\boldsymbol{\eta}, \mathbf{\Sigma}$ and $\sigma^2$ obtained from the original and the transformed configurations through the $\hat{\mathrm{R}}$ \citep{gelman1992inference}, treating the chains as targeting the same distribution.
Since the parameters are identified only up to similarity transformations, the posterior draws are made comparable with the standard approach of \citet{dryden2021regression} and \citet{di2024bayesian}, described in Appendix~\ref{app:Identification}, which is applied in the same way to the draws and to the true values of the parameters. All summaries below refer to the identified draws, so that coverage and interval length are evaluated on the same scale as the generating values.
% \textcolor{red}{[Over which quantities is the coverage of $\boldsymbol\eta$ computed (each coordinate of the registered landmarks, pooled over datasets?), and what is the length reported for $\boldsymbol\Sigma$ (average over its entries?)]}

\begin{table}[t]
\centering
\footnotesize
\setlength{\tabcolsep}{3.5pt}
\caption{Recovery of the shared boundary $\boldsymbol{\eta}$ and of the variance components $\boldsymbol{\Sigma}$ and $\sigma^2$, by scenario. Cov.: empirical coverage of the $95\%$ credible intervals; Len.: average length of the intervals. The coverage of $\sigma^2$ is not reported without warping, since the true value $\sigma^2=0$ is outside the support of the prior.}
\label{tab:acc_scenarios}
\begin{tabular}{llrrrrrr}
\toprule
 & & \multicolumn{2}{c}{$\boldsymbol{\eta}$} & \multicolumn{2}{c}{$\boldsymbol{\Sigma}$} & \multicolumn{2}{c}{$\sigma^2$} \\
\cmidrule(lr){3-4}\cmidrule(lr){5-6}\cmidrule(lr){7-8}
Warp & Shape & Cov. & Len. & Cov. & Len. & Cov. & Len. \\
\midrule
No warping     & Sym.  & 0.934 & $4.438 \times 10^{-4}$ & 0.983 & $9.542 \times 10^{-8}$ & -- & $1.127 \times 10^{-5}$ \\
            & Asym. & 0.923 & $6.921 \times 10^{-4}$ & 0.967 & $2.595 \times 10^{-7}$ & -- & $1.613 \times 10^{-5}$ \\
\midrule
Small warping & Sym.  & 0.940 & $4.632 \times 10^{-4}$ & 0.833 & $1.969 \times 10^{-7}$ & 0.900 & $7.829 \times 10^{-4}$ \\
            & Asym. & 0.949 & $5.939 \times 10^{-4}$ & 0.817 & $2.979 \times 10^{-7}$ & 0.800 & $6.775 \times 10^{-4}$ \\
\midrule
Moderate warping & Sym.  & 0.959 & $4.446 \times 10^{-4}$ & 0.750 & $2.150 \times 10^{-7}$ & 0.750 & $1.299 \times 10^{-3}$ \\
            &Asym. & 0.950 & $4.844 \times 10^{-4}$ & 0.817 & $2.341 \times 10^{-7}$ & 0.850 & $1.194 \times 10^{-3}$ \\
\bottomrule
\end{tabular}
\end{table}

\begin{table}[t]
\centering
\setlength{\tabcolsep}{10pt}
\renewcommand{\arraystretch}{1.2}
\caption{Recovery of the total covariance of the landmark coordinates, by scenario: relative Frobenius error of the estimated covariance, and empirical coverage of the $95\%$ credible intervals for the entries of the covariance matrices, excluding the structural zeros. Each cell reports the mean over the $20$ datasets of the scenario, followed in parentheses by the $2.5\%$ and $97.5\%$ quantiles across datasets.}
\label{tab:sim_cov}
\begin{tabular}{llcc}
\toprule
 & & Frobenius error & Coverage \\
Warp & Shape & Mean (q$_{2.5}$, q$_{97.5}$) & Mean (q$_{2.5}$, q$_{97.5}$) \\
\midrule
No warping       & Sym.  & 0.050 (0.032, 0.075) & 0.924 (0.751, 1) \\
                 & Asym. & 0.045 (0.031, 0.061) & 0.891 (0.751, 1) \\
\midrule
Small warping    & Sym.  & 0.046 (0.031, 0.085) & 0.899 (0.489, 1) \\
                 & Asym. & 0.052 (0.032, 0.091) & 0.878 (0.461, 1) \\
\midrule
Moderate warping & Sym.  & 0.049 (0.029, 0.089) & 0.808 (0.274, 1) \\
                 & Asym. & 0.042 (0.028, 0.079) & 0.888 (0.349, 1) \\
\bottomrule
\end{tabular}
\end{table}

Table~\ref{tab:acc_scenarios} reports the empirical coverage and the average length of the $95\%$ credible intervals, and Table~\ref{tab:conv_scenarios} in Appendix~\ref{app:sim} the convergence diagnostics. For $\boldsymbol\eta$, coverage is computed separately for each coordinate of each registered landmark and then averaged, and for $\boldsymbol\Sigma$ for each of its entries (lower triangular elements), while the interval length is the average length of the corresponding credible intervals. The shared boundary, which is the main parameter of interest, is recovered well in all scenarios, with coverage between $0.92$ and $0.96$, the lowest values being in the absence of warping ($0.92$ and $0.93$), and with interval lengths between $4.4\times10^{-4}$ and $6.9\times10^{-4}$ on the scale of the identified template, which do not increase with the intensity of the warping. This is not an in-model result, since the true shared boundary is the Procrustes mean of the hearts and not a spline curve, and it shows that the model recovers the common structure of the outlines even when this does not follow the representation we use. The convergence diagnostics are acceptable for most parameters, but in some datasets the effective sample size is about $30$ for $\boldsymbol\eta$, $\boldsymbol\Sigma$ and $\sigma^2$, and $\hat R$ reaches $1.10$ for $\boldsymbol\eta$ and $1.11$ for $\sigma^2$, so that the coverages of these datasets should be read with care.

The variance components are recovered less sharply, and there are two reasons for this. First, since the true shared boundary is not a spline curve, the shared boundary and the variance components compete for the same variability, and it is not surprising that part of it is taken by the shared boundary at the expense of $\boldsymbol\Sigma$. Second, the warping variance cannot be zero, since $\sigma^2=0$ lies on the boundary of the parameter space and the inverse gamma prior assigns no mass near it, so that the model always attributes part of the variability to the warping. Without warping, the posterior of $\sigma^2$ concentrates on small values (posterior median $2.089\times10^{-5}$, 95\% CI $[1.439\times10^{-5},\,3.053\times10^{-5}]$ in the asymmetric case, and $1.308\times10^{-5}$, 95\% CI $[8.621\times10^{-6},\,1.992\times10^{-5}]$ in the symmetric one), its coverage cannot be computed, and the coverage of $\boldsymbol\Sigma$ remains close to the nominal level ($0.98$ and $0.97$). When the warping is present, the coverage drops to $0.75$--$0.83$ for $\boldsymbol\Sigma$ and to $0.75$--$0.90$ for $\sigma^2$, so that the credible intervals are too narrow for the uncertainty on how the variability is split between the two components. This is consistent with the structure of Section~\ref{sec:variance}, since, once the warping is present, $\boldsymbol\Sigma$ and $\sigma^2\boldsymbol\Omega(\boldsymbol\eta)$ share the variability around $\boldsymbol\eta$, and the data separate them only through the different covariance structure of the two terms.

Table~\ref{tab:sim_cov} looks at the total covariance among the landmark coordinates, which combines the two components through Equation~\eqref{eq:marginal_model222}. The true and the estimated matrices are expressed in the same registered frame (Appendix~\ref{app:Identification}), and the entries that are structurally zero in this frame are excluded from the coverage. The total covariance is recovered well in all six scenarios. The mean relative Frobenius error lies between $0.042$ and $0.052$, with the $97.5\%$ quantile across datasets below $0.092$, and the mean coverage of the entries is between $0.81$ and $0.92$, close to the nominal level and without a clear dependence on the intensity of the warping or on the symmetry of the template. The coverage varies considerably across datasets, with the $2.5\%$ quantile between $0.27$ and $0.49$ when the warping is present. Since the entries of the covariance are functions of only a few parameters, they are strongly dependent, and the coverage should be read as a summary of each dataset and not as an average of independent intervals. When the warping is present, the coverage of the total covariance is higher than that of $\boldsymbol\Sigma$ and comparable to or higher than that of $\sigma^2$ (Table~\ref{tab:acc_scenarios}), which suggests that the data determine the total variability better than the way in which it is split between the two components.

% \textcolor{red}{[For Gian Mario: the coverages in Table~\ref{tab:sim_cov} look suspicious. Without warping they are about $0.49$--$0.50$ in every dataset, with the warping the $2.5\%$ quantile is also about $0.48$--$0.49$, and the relative Frobenius error reaches $54$. Please check in the code which entries are counted (for instance, whether half of them are structural zeros) and how the relative error is defined, before we interpret the table.]} 

The scenarios without warping confirm this picture. The relative Frobenius error ($0.050$ and $0.045$ for the symmetric and the asymmetric template) and the coverage ($0.92$ and $0.89$) are in line with those of the scenarios with warping, even though the true covariance contains only the error term $\boldsymbol\Sigma\otimes\mathbf I_k$ whereas the estimated one always includes a positive warping term $\sigma^2\boldsymbol\Omega(\boldsymbol\eta)$, for the reason given above. The posterior of $\sigma^2$ concentrates on small values, so that this additional term is small compared with the error term and does not bias the total covariance appreciably.

\section{Applications} \label{sec:Application}
\subsection{Sparid Fishes}\label{sec:Application_Fishes}
We analyzed the landmark data of \citet{colangelo2019developmental}, who studied ontogenetic shape variation in four sparid fishes of the genus \textit{Diplodus}, \textit{D.~annularis}, \textit{D.~puntazzo}, \textit{D.~sargus} and \textit{D.~vulgaris}. The fish were sampled at ten sites along the coast of Giglio Island (central Tyrrhenian Sea), using hand nets in nursery areas for juveniles and spear fishing for adults. The dataset comprises $390$ individuals, $291$ juveniles and $99$ adults (Table~\ref{tab:sample}). Each specimen is described by $19$ landmarks placed along the body outline: five anatomical landmarks (one at the mouth and four on the back) and $14$ equally spaced semilandmarks between them (Figure~\ref{fig:fish}). Further material on this application is reported in Appendix~\ref{sec:fishes}.

We first fitted the model separately to each of the eight species-by-life-stage groups. The spline basis for the polar representation has $J = 19$ basis. We used weakly informative hyperparameters throughout: inverse gamma priors on the smoothing variances $\tau^2_1$ and $\tau^2_2$ with $a_\tau = 1$ and $b_\tau = 10^{-5}$, an inverse gamma prior on $\sigma^2$ with $a_\sigma = 10$ and $b_\sigma = 1\times10^{-4}$, an inverse Wishart prior on $\boldsymbol{\Sigma}$ with hyperparameters $a_\Sigma = 4$ and $b_\Sigma = 0.01$, and a Gaussian prior on $\boldsymbol{\phi}$ with mean $\mathbf{m}_\phi = \mathbf{0}$ and covariance $\boldsymbol{\Lambda}_\phi = \mathbf{I}_{k}$. For each group we ran the MCMC algorithm for $3\times10^5$ iterations, discarding the first $10^5$ as burn-in, and keeping one draw every $100$ iterations, which gives $2{,}000$ posterior samples per group.

% \textcolor{red}{[TO DO: report $J$ and the values of $a_\tau = 1$, $b_\tau = 10^{-5}$, $a_\sigma = 10$, $b_\sigma = 1\times10^{-4}$, $a_\Sigma$, $b_\Sigma$, $\mathbf{m}_\phi = \mathbf{0}$ and $\boldsymbol{\Lambda}_\phi = \mathbf{I}_{k}$, and the MCMC settings.]}

\begin{figure}[h!]
\centering{\includegraphics[scale=0.78]{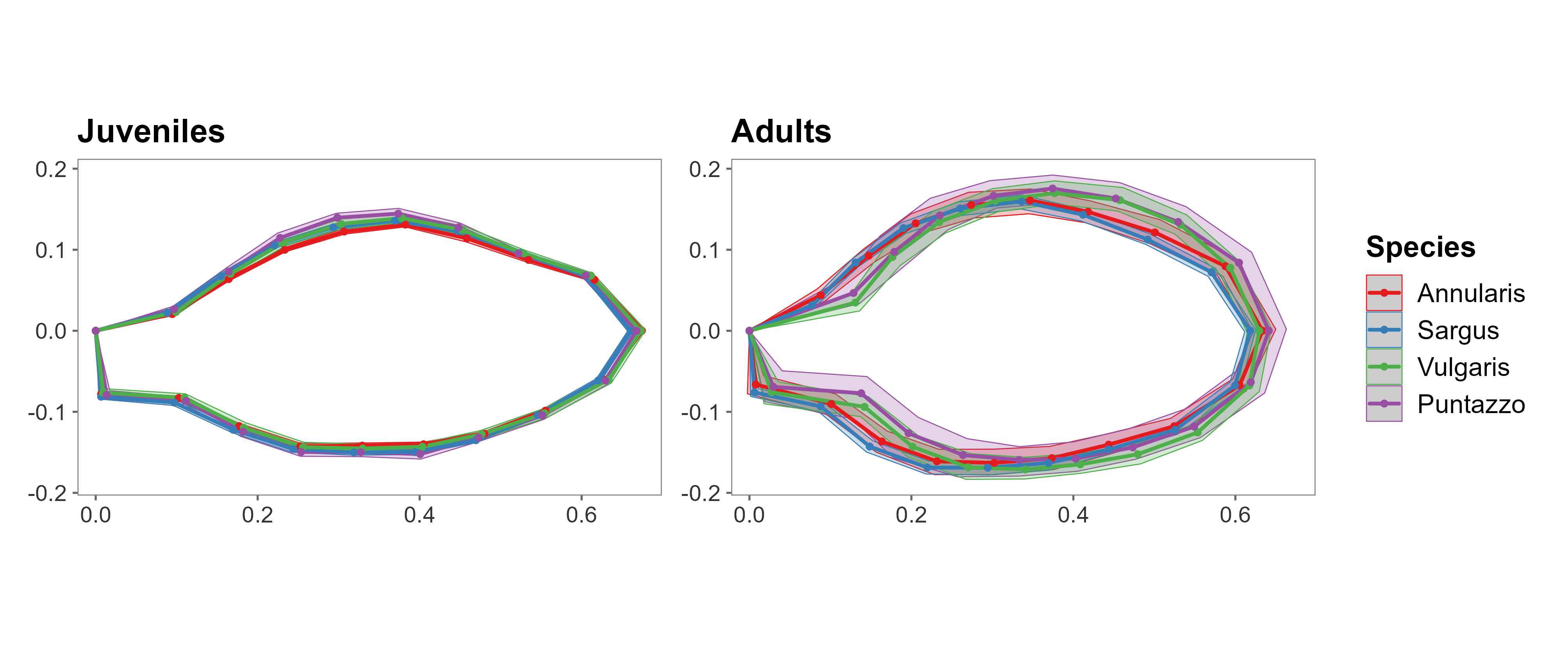}}
\caption{Identified posterior means of $\boldsymbol{\eta}$ (Appendix~\ref{app:Identification})
for each species and life stage, with pointwise $95\%$ credible bands.}
\label{Fig:Mean_Fishes}
\end{figure}

Figure~\ref{Fig:Mean_Fishes} shows the posterior mean shapes $\boldsymbol{\eta}$ of the eight groups, with pointwise $95\%$ credible bands. Within each life stage, the four species are similar to one another and their credible bands overlap over most of the outline. The two life stages, in contrast, show visible differences in shape, which suggests that the life stage contributes more to the variation among the mean shapes than the species does. To quantify this, we decomposed the variability among the eight group means in the spirit of Procrustes ANOVA \citep{goodall1991procrustes}. At each MCMC iteration $m$, let $d_{ij}^{(m)}=d_F(\boldsymbol{\eta}_{[i]}^{(m)},\boldsymbol{\eta}_{[j]}^{(m)})$ denote the full Procrustes distance between the mean shapes $\boldsymbol{\eta}_{[i]}$ and $\boldsymbol{\eta}_{[j]}$ of groups $i$ and $j$, and define
\[
SS_T^{(m)}=\frac1N\sum_{i<j}\big(d_{ij}^{(m)}\big)^2,\qquad
SS_W^{(m)}=\sum_{\mathcal{L}}\frac1{|\mathcal{L}|}\sum_{i<j\in \mathcal{L}}\big(d_{ij}^{(m)}\big)^2,\qquad
SS_B^{(m)}=SS_T^{(m)}-SS_W^{(m)},
\]
where $N=8$, and $\mathcal{L}$ runs over the two life stages (juveniles and adults), each containing $|\mathcal{L}|=4$ groups. Thus, $SS_W$ measures the variability between species within a life stage, and $SS_B$ measures the variability between life stages. We summarized the stage effect by the proportion $SS_B/SS_T$. Its posterior median is $0.67$ ($95\%$ credible interval $[0.60,\,0.73]$), whereas, if the life stage had no effect, the expected value of this proportion would be $1/7 \approx 0.14$, that is, the ratio between the degrees of freedom between stages and the total ones. Roughly two thirds of the variability among the eight mean shapes is therefore associated with the life stage, while the remaining third reflects differences between species within a stage, including possible differences in their ontogenetic trajectories. The mean shapes of different species at the same life stage are thus closer to each other than the mean shapes of the same species at different life stages, in agreement with \citet{colangelo2019developmental}.

The magnitude of the ontogenetic change is not the same across species (Table~\ref{tab:stage}). \textit{D.~vulgaris} and \textit{D.~annularis} show the largest juvenile--adult distances, \textit{D.~sargus} the smallest, and \textit{D.~puntazzo} lies in between, with the widest credible interval, which reflects its smaller samples ($48$ juveniles and $18$ adults). The posterior probability that the change is larger in \textit{D.~annularis} than in \textit{D.~sargus} is close to one, while the remaining contrasts are less pronounced, since \textit{D.~vulgaris} exceeds \textit{D.~puntazzo} with posterior probability $0.94$ and \textit{D.~annularis} exceeds \textit{D.~puntazzo} with probability $0.77$. This distance measures the magnitude of the ontogenetic change and not its direction, so that these results neither confirm nor contradict the finding of \citet{colangelo2019developmental} that only \textit{D.~puntazzo} follows a different trajectory.

\begin{figure}[h!]
\centering{\includegraphics[scale=0.88]{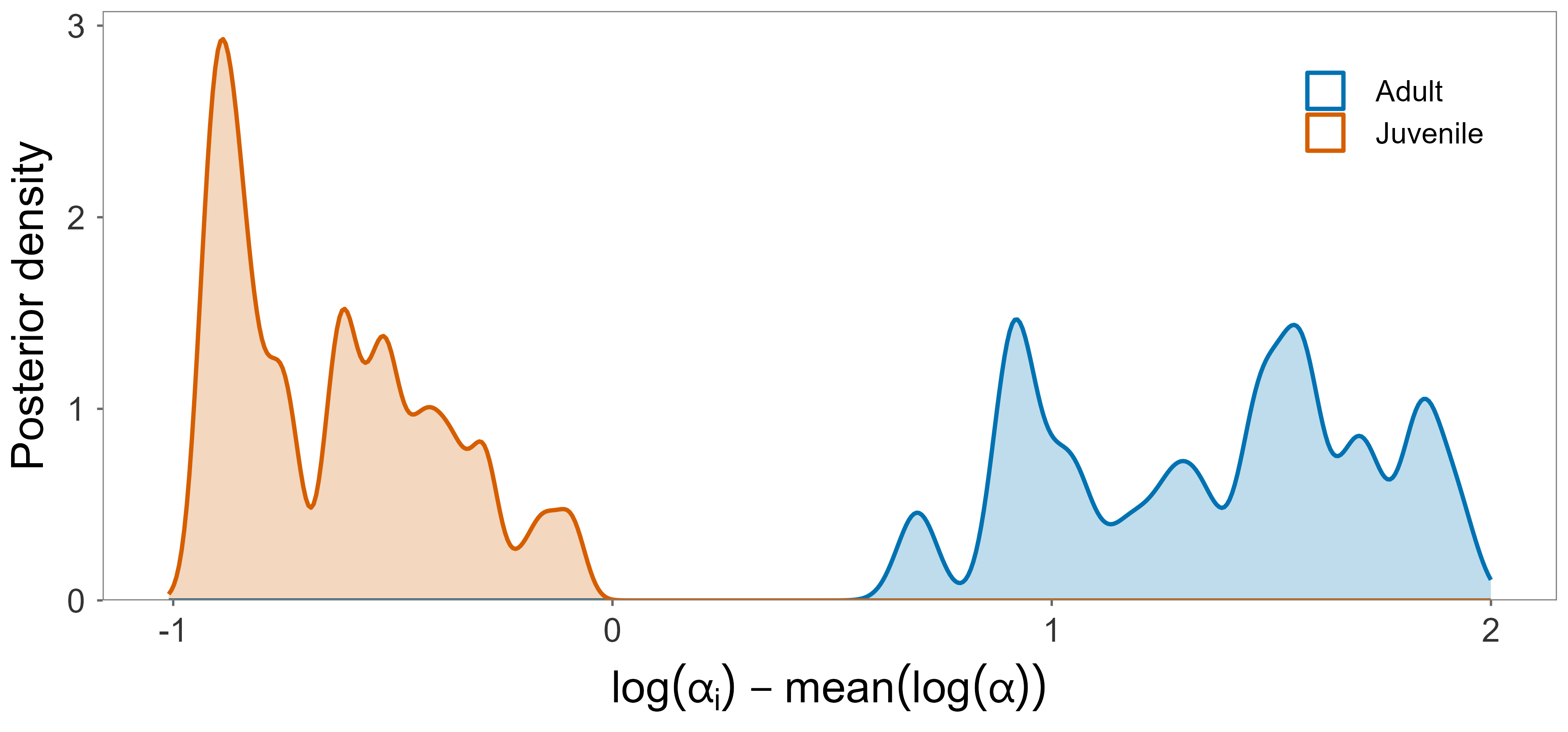}}
\caption{Posterior density of the relative size $\log(\alpha_i)$ minus the mean of $\log(\alpha_1),\dots,\log(\alpha_n)$ (Appendix~\ref{app:Identification}) in the joint model for \textit{D.~sargus}, pooled over the specimens of each life stage.}
\label{Fig:size_Fishes}
\end{figure}

Finally, we fitted a single model to all the $120$ specimens of \textit{D.~sargus}, juveniles and adults together. We chose this species because it has the largest adult sample ($38$ specimens) together with a large juvenile sample ($82$), so that both life stages contribute substantially to the joint fit, and because its ontogenetic trajectory in the original study was similar to those of \textit{D.~annularis} and \textit{D.~vulgaris}, so that it is not expected to be atypical within the genus \citep{colangelo2019developmental}. Here the shared boundary is common to the two life stages, whose mean shapes differ, and the difference between them is described by the individual warpings and by
$\boldsymbol\Sigma$. The aim of this fit is a check on the similarity parameters, which are usually regarded as nuisance parameters (Section~\ref{sec:model}), and in particular on whether the sizes $\alpha_i$ recover the differences in size among the specimens. Figure~\ref{Fig:size_Fishes} shows the relative size defined in Appendix~\ref{app:Identification}, whose posterior distributions separate juveniles and adults, with adults concentrated on larger values, as expected.

\subsection{European beech leaves}\label{sec:Application_leaves}

In a second application, we study how different treatments and species mixing conditions in an experimental setting affect the shape of plant leaves. Data were collected from an outdoor-sheltered experiment in the Experimental Botanical Garden of the University of Göttingen (see \citet{Paligi2024} for details), in cooperation with the larger forestry experimental research group EnriCo. Fresh leaves of juvenile beech trees grown in the experiment were harvested at the same time of the entire tree in August-September 2021. The experiment was performed in an outdoor shelter, where juvenile trees (3 years old European beech (\textit{Fagus sylvatica}, Fs) and Douglas fir (\textit{Pseudotsuga menziesii}, Pm), 4 years old Norway spruce (\textit{Picea abies}, Pa)) were grown in pots of 4 individuals, following different mixture, water and nitrogen levels. 
The species mixture treatment consisted of: beech-beech (Fs-Fs), beech-Spruce (Fs-Pa), beech-Douglas (Fs-Pm), Spruce-Spruce (Pa-Pa), and Douglas-Douglas (Pm-Pm); however, here we only consider the beech leaves taken from the either pure beech or beech combination pots, that is Fs-Fs, Fs-Pa, Fs-Pm. In the case of mixed plots, each species had two trees planted diagonally. 
For each tree, all leaves were harvested and a sample of 60 to 120 leaves were scanned on a flatbed scanner (Epson), from which the 20 biological landmarks were manually labeled.

Four treatment levels were applied in the original experiment: Control (Con), Water reduction (Wr), Nitrogen addition (Na), and both water reduction and Nitrogen addition (WrNa). Each pot of species mixture was then assigned to one of the four treatment yielding 12 possible species mixture-treatment combinations. For a summary of the data see table \ref{tab:leaves}

Finally, all plants were harvested for biomass measurements. Both the root system as well as the stem and branches were then dried and weighed. Due to the morphological nature of beech leaves, we selected 20 biological landmarks on the boundary going clockwise, beginning at the petiole (\textit{i.e.} where the leaf meets the stem), at the end of each veins, and the tip. The landmarks were selected trying to account both biological relevant points and the overall curvature of the base and tip of the shapes.

The main research question driving the experiment was to evaluate the effects, if any, the species mixtures had on the overall health of the beech trees. Here we use the shape variation of the juvenile trees leaves as a proxy. For the ongoing model fitting, we select $J=19$ basis functions while for the variances $\tau_1^2$ and $\tau_2^2$ the hyperparameters has been set as $a_\tau=1$ and $b_\tau=10^{-5}$. The warping variance $\sigma^2$ has an inverse gamma prior with $a_\sigma=10$ and $b_\sigma=1\times10^{-4}$. The residual covariance matrix $\boldsymbol\Sigma$ follows an inverse Wishart prior with $a_\Sigma=4$ and $b_\Sigma=0.01$, while the vector $\boldsymbol\phi$ is assigned a Gaussian prior centred at $\mathbf m_{\boldsymbol\phi}=\mathbf 0$ with covariance matrix $\boldsymbol\Lambda_{\boldsymbol\phi}=\mathbf I_k$.

\begin{figure}[h!]
\centering{\includegraphics[scale = 0.5]{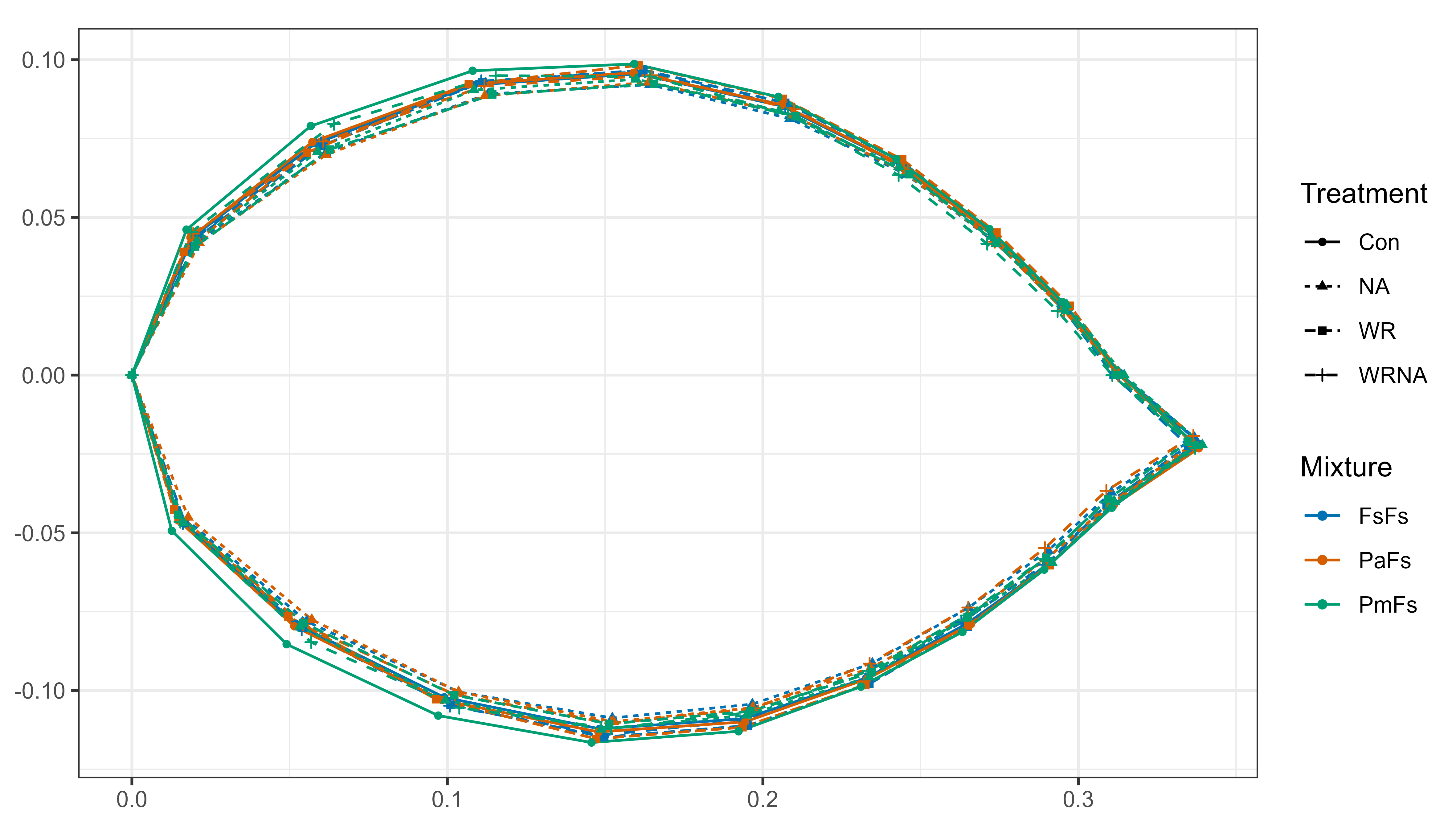}}
\caption{Posterior mean shapes with corresponding $95\%$ CI in the k landmarks for the different combinations species mixture and Treatment.}
\label{Fig:Mean_leaves_all}
\end{figure}

We fitted three separate models to compare the shape of the leaves in the three groups. Figure~\ref{Fig:Mean_leaves} (Appendix~\ref{sec:leaves}) shows the posterior mean shapes of the beech leaves. The three means are very similar and show almost complete overlap along the whole contour. The only visible difference is on the upper margin, between the base and the widest part of the blade, where the leaves of the Fs-Pm mixture are slightly more convex than the other two, which are nearly indistinguishable. These differences are small, which suggest that the effect of the species mixture on the shape of the leaves appears to be modest or nonexistent. We then attempt to understand if the different treatments could have an effect on the different shapes and or size inside the same mixture pot. Figure~\ref{Fig:Mean_leaves_all} shows the posterior identified $\boldsymbol{\eta}$ for each combination of Mixture-Treatment. To quantify this, we compared, for each mixture, the average full Procrustes distance between the posterior mean shapes of the four treatments with the average distance between the same treatment in that mixture and in the other two. A ratio below one would indicate that treatments perturb the shape less than the change of mixture does. The posterior of this ratio is above one in all three mixtures, although to a different extent. For the Fs-Fs mixture it is essentially equal to one (median $1.03$, 95\% credible interval $[1.00, 1.05$]), meaning that differences among treatments are about as large as differences between mixtures. For the Pa-Fs mixture the ratio is moderately larger (median $1.13$, $95\%$ credible interval $[1.09, 1.17]$), and it is largest for the Pm-Fs mixture (median $1.26$, $95\%$ credible interval $[1.23, 1.29$]), where the credible interval is well separated from one. Since the differences between mixtures were already small, these results suggest that the treatments have an effect on leaf shape that is comparable to, and for the Pa-Fs and Pm-Fs mixtures larger than, that of the mixture itself, with the strongest effect in the Pm-Fs case.

% \textcolor{red}{[For Gian Mario: (1) please confirm that all the images share a common unit of length (e.g.\ mm), otherwise $\alpha_i$ does not measure the size of the fish; (2) please compare the relative size with the logarithm of the centroid size of each configuration, centered in the same way. A referee will ask what the model adds to the centroid size, and the answer could be the uncertainty on the size, or its correlation with the centroid size.]}

\section{Discussion}\label{sec:discussion}

We have proposed a Bayesian model for samples of planar closed outlines observed at corresponding landmarks, in which each outline is represented as a smooth random deformation of a shared star-shaped boundary, with additional residual variation at the landmarks, and translation, rotation and scale are integrated out. The simulations suggest that the shared boundary can be recovered well from a moderate number of landmarks, even when the latent mean shape does not follow the assumed model. However, since the data inform the template only at the observed landmarks (which are the same for each curve), its behavior between them is necessarily determined by the chosen representation and its prior specification.

We have adopted cubic B-splines to model the log-radius of the shared boundary, as they provide a convenient framework for imposing closure constraints and incorporating smoothness and symmetry penalties. This choice is not essential to the model, however, and alternative representations could be considered without altering the remaining structure, such as elliptic or radial Fourier series \citep{kuhl1982elliptic, bonhomme2014momocs}, periodic wavelets --- which could better accommodate sharp localized features \citep{waveletsDavatzikos} ---, or Gaussian processes with periodic covariance functions \citep{aftab2019spatio}. The number of landmarks guides the choice of basis dimension, since increasing the number of specimens improves the precision of the estimated landmark configuration, but does not provide additional information about the boundary between landmarks. Consequently, a basis dimension of the order of the number of landmarks appears reasonable, while the prior on the smoothing parameters plays a particularly important role in determining the resulting estimated shape. Although the inverse-gamma prior adopted here is conventional \citep{lang2004bayesian}, alternative scale-dependent or penalized-complexity priors \citep{Klein2016-ScaledependentPriorsVariance, Simpson2017-PenalisingModelComponent, ventrucci2016penalized} could provide a more interpretable specification of the degree of shrinkage, for instance by defining deviations relative to a symmetric or circular template.

A further aspect concerns the correspondence between landmarks across specimens. This assumption is natural when landmarks represent anatomically homologous locations, but is less straightforward for semilandmarks placed at equal spacing along an outline, as in the fish application, where correspondence is partly arbitrary. In the proposed model, the angular positions of landmarks on the shared boundary are estimated, allowing some flexibility in the template configuration. However, this does not fully account for differences in the registration of individual outlines. Incorporating elastic registration into the model would allow correspondence along the boundary to be estimated jointly with the shared shape, reducing dependence on the initial placement of semilandmarks \citep{strait2019automatic, zhang2024bayesian}.

Concerning the covariance structure, the simulations indicate that the total covariance can be recovered reasonably well, although its decomposition into the two components is less precise, as both can account for variability observed at the same landmarks, and, when the true boundary is not a spline curve, the shared boundary competes with them for the same variability. This distinction becomes particularly relevant when the data exhibit little or no warping, since in that case the true warping variance lies on the boundary of the parameter space, which cannot be attained under the continuous prior adopted here. A prior with positive mass at zero \citep{fruhwirth2010stochastic} would allow the model to switch off the deformation component when supported by the data, potentially improving the identifiability of the covariance decomposition and providing a direct assessment of whether individual deformations are needed. The posterior of the shared boundary also mixes slowly, and long chains are needed (Section~\ref{sec:Simulation}); samplers that update the angles and the spline coefficients jointly, for instance through Hamiltonian Monte Carlo, could reduce the computational cost.

The deformation model also imposes some restrictions on the types of individual variation that can be accommodated. While the shared boundary is required to be star-shaped, individual outlines need not satisfy this property. Nevertheless, uniform components of deformation, such as stretching and shear, are not explicitly modeled and are therefore treated as residual variation that inflates $\boldsymbol\Sigma$; they could be included by adding a term $\boldsymbol{\eta}\mathbf{U}_i^\top$ to $\boldsymbol{\mu}_i$, with $\mathbf{U}_i$ a random symmetric traceless $2\times2$ matrix. The Tps does not guarantee injectivity, so sufficiently large deformations may result in folding of the plane. Such deformations are discouraged through the prior on the warping variance, but could instead be ruled out by construction using derivative constraints on the Tps \citep{bookstein1993thin}, at the cost of increased computational complexity.

In the fish application, differences between juvenile and adult mean shapes are more pronounced than differences between species within the same developmental stage, in agreement with \citet{colangelo2019developmental}. These comparisons are obtained by fitting separate models to predefined groups. A natural extension would therefore be to model the shared boundary as a function of covariates, for instance through a vector-valued structured additive predictor on the constrained spline coefficients \citep{Scheipl2015-FunctionalAdditiveMixed}. This would allow the effects of life stage, species or treatment to be estimated jointly, while random effects could accommodate more complex experimental designs.

The two remaining applications show the model at work outside the fish data. In the beech leaf experiment, the estimated mean shapes are very similar across species mixtures and treatments, and the distance ratios of Section \ref{sec:Application_leaves} are best read as descriptive summaries of how the fitted group shapes differ, not as tests of treatment effects. The reason lies in the design: leaves are nested within trees and trees within pots, while treatments were assigned to pots, so the leaf-level likelihood treats as independent observations that are not, and the credible intervals for treatment contrasts are likely to be too narrow. The covariate extension sketched above offers a natural remedy, with the shared boundary depending on mixture and treatment and with tree- and pot-level random effects absorbing the clustering. The trilobite outlines, in turn, show that the construction is not tied to living organisms.

% Overall, the framework offers a coherent generative model linking sparse landmark observations to a continuous common boundary and spatially structured individual variation. Its principal strengths are the explicit treatment of similarity transformations, the interpretable latent template, and the covariance decomposition arising from smooth random warping. The main limitations concern representing the boundary between landmarks, identifying and calibrating variance components, topological behavior under large deformations, and the treatment of correspondence and hierarchical sampling. Addressing these aspects through targeted simulation checks, comparisons with simpler models, and covariate-dependent extensions would help clarify when the additional flexibility yields substantive inferential gains.

\clearpage
\paragraph{Acknowledgment]}    
The authors thank Daniele Ventura for sharing the Sparid fish data, Sharath Paligi and Alice Penanhoat for sharing the Leaves data, and Riccardo Racca for helpful discussions on the warping topic.

\paragraph{funding}
The third author was supported by the German Research Foundation (DFG) through the Research Training Group 2300: Enrichment of European beech Forests with Conifers (316045089/GRK2300)

\bibliographystyle{plainnat} 
\bibliography{References}
\newpage
\appendix
\counterwithin{figure}{section}
\counterwithin{table}{section}     
\counterwithin{equation}{section}  
\clearpage

\section{Details on the spline representation of the shared mean}\label{app:spline}

\subsection{Knots and design matrix} 
The landmark angles $\boldsymbol{\theta}$ are unknown and vary during
sampling. We therefore fix an equidistant knot sequence over the periodic domain $[0, 2\pi]$ independently of their
current values, so that the basis remains unchanged throughout the MCMC
iterations.
Let $L$ denote the number of internal intervals, defining a primary knot spacing $\Delta = \frac{2\pi}{L}$. To prevent edge artifacts and ensure full support for degree $d = 3$ (cubic) splines near $0$ and $2\pi$, we extend the knot sequence symmetrically by adding $d$ knots outside both domain boundaries:
\begin{equation}
    \boldsymbol{\xi} = \Big( -d\Delta, \, -(d-1)\Delta, \, \dots, \, 0, \, \Delta, \, 2\Delta, \, \dots, \, 2\pi, \, 2\pi + \Delta, \, \dots, \, 2\pi + d\Delta \Big)^\top.
\end{equation}
This extended sequence yields a total of $J = L + d$ cubic B-spline basis functions. 
Let $\mathbf{b}(\theta) =
(B_1(\theta),\dots,B_J(\theta))^\top$. Evaluating the basis at the
landmark angles gives the design matrix
\begin{equation}
    \mathbf{B}(\boldsymbol{\theta})
    =
    \begin{bmatrix}
        \mathbf{b}(\theta_1)^\top \\
        \vdots \\
        \mathbf{b}(\theta_k)^\top
    \end{bmatrix}
    \in \mathbb{R}^{k\times J}.
\end{equation}
The corresponding vector of log-radii is
$\zeta(\boldsymbol{\theta}) =
\mathbf{B}(\boldsymbol{\theta})\boldsymbol{\beta}$.
Although the design matrix changes with the landmark angles, the basis
functions themselves remain fixed.

\subsection{Constraints and reparameterization of the spline coefficients} \label{App:subspace}
To remove the non-identifiable constant, which lies in the null space of $\mathbf{P}(\tau^2_1, \tau^2_2)$, and to enforce the closure of the curve, we represent $\boldsymbol{\beta}$ through an unconstrained vector $\boldsymbol{\gamma} \in \mathbb{R}^{J-4}$, following the procedure of \citet{kneib2019modular}.% the algorithm of \citet{rue2005gaussian} for sampling from constrained Gaussian Markov random fields could be used as well. <
In matrix form, the closure constraints are $\mathbf{A}_{\mathrm{per}}\boldsymbol{\beta}=\mathbf{0}$, where
$$
\mathbf{A}_{\mathrm{per}}
    =
    \begin{bmatrix}
        \left(\mathbf{b}(0)-\mathbf{b}(2\pi)\right)^\top \\
        \left(\mathbf{b}'(0)-\mathbf{b}'(2\pi)\right)^\top \\
        \left(\mathbf{b}''(0)-\mathbf{b}''(2\pi)\right)^\top
    \end{bmatrix}
    \in\mathbb{R}^{3\times J},
$$
and we stack them with the sum-to-zero constraint in the full-rank matrix
\begin{equation}
    \mathbf{A} = \begin{bmatrix} \mathbf{1}_J^\top \\ \mathbf{A}_{\mathrm{per}} \end{bmatrix} \in \mathbb{R}^{4 \times J}.
\end{equation}
Let $\bar{\mathbf{A}} \in \mathbb{R}^{(J-4) \times J}$ be a matrix whose rows are the eigenvectors of $\mathbf{A}^\top \mathbf{A}$ associated with the zero eigenvalue, so that $\bar{\mathbf{A}}\mathbf{A}^\top = \mathbf{0}$ and $\mathbf{F} = [\mathbf{A}^\top, \bar{\mathbf{A}}^\top]^\top$ is a $J \times J$ full-rank matrix, and let $\mathbf{C} \in \mathbb{R}^{J \times (J-4)}$ be the matrix of the last $J-4$ columns of $\mathbf{F}^{-1}$. Then $\mathbf{A}\mathbf{C} = \mathbf{0}$, and every coefficient vector $\boldsymbol{\beta}$ that satisfies $\mathbf{A}\boldsymbol{\beta}=\mathbf{0}$ is uniquely represented as
\begin{equation}
    \boldsymbol{\beta} = \mathbf{C} \boldsymbol{\gamma}, \qquad \boldsymbol{\gamma} = \bar{\mathbf{A}}\boldsymbol{\beta} \in \mathbb{R}^{J-4},
\end{equation}
so that the log-radii at the landmarks are $\zeta(\boldsymbol{\theta}) = \mathbf{B}(\boldsymbol{\theta}) \mathbf{C}\boldsymbol{\gamma}$. This reparameterization reduces the dimension of the sampling space from $J$ to $J-4$, and the closure of the curve, with continuous first and second derivatives, and the sum-to-zero constraint hold for every $\boldsymbol{\gamma}$, without constrained updates during sampling.
% For the time being, we are working with the simplifying assumption that $K = K_{1} + K_{2}$
% First, we perform an spectral decomposition of $K$:
% \begin{equation}
%     K = U \Lambda U^\top,
% \end{equation}
% where $\Lambda = \operatorname{diag}(\lambda_1, \dots, \lambda_J)$ contains ordered eigenvalues. We partition $U = [U_{\text{pos}} \mid U_{\text{null}}]$, where $U_{\text{null}} \in \mathbb{R}^{J \times k_{\text{null}}}$ contains the eigenvectors corresponding to near-zero eigenvalues ($\lambda \le \text{tol}$).
\clearpage
\newpage
\section{Details on the warping} 
\label{App:Warping}

\subsection{Scale equivariance of the warping prior}\label{App:scale}
Let $a>0$, $u_h=\|\boldsymbol{\eta}_h\|^2$ and $\mathbf{Q}_{hl}=\|\boldsymbol{\eta}_h-\boldsymbol{\eta}_l\|^2$.
The column space of $[\mathbf{1}_k,\boldsymbol{\eta}]$ does not change under
$\boldsymbol{\eta}\mapsto a\boldsymbol{\eta}$, so we can take
$\mathbf{D}(a\boldsymbol{\eta})=\mathbf{D}(\boldsymbol{\eta})$. From the
kernel, $\mathbf{S}(a\boldsymbol{\eta}) = a^2\mathbf{S}(\boldsymbol{\eta}) + a^2\log(a)\,\mathbf{Q}$,
and $\mathbf{Q} = \mathbf{u}\mathbf{1}_k^\top + \mathbf{1}_k\mathbf{u}^\top - 2\boldsymbol{\eta}\boldsymbol{\eta}^\top$.
Since $\mathbf{1}_k^\top\mathbf{D}(\boldsymbol{\eta})=\mathbf{0}$ and $\boldsymbol{\eta}^\top\mathbf{D}(\boldsymbol{\eta})=\mathbf{0}$,
\[
\mathbf{Q}\mathbf{D}(\boldsymbol{\eta}) = \mathbf{1}_k(\mathbf{u}^\top\mathbf{D}(\boldsymbol{\eta})), \qquad
\mathbf{D}(\boldsymbol{\eta})^\top\mathbf{Q}\mathbf{D}(\boldsymbol{\eta})=\mathbf{0},
\]
so that
\[
\mathbf{D}(\boldsymbol{\eta})^\top\mathbf{S}(a\boldsymbol{\eta})\mathbf{D}(\boldsymbol{\eta})=a^2\mathbf{D}(\boldsymbol{\eta})^\top\mathbf{S}(\boldsymbol{\eta})\mathbf{D}(\boldsymbol{\eta})
,\quad
\mathbf{S}(a\boldsymbol{\eta})\mathbf{D}(\boldsymbol{\eta})=a^2\mathbf{S}(\boldsymbol{\eta})\mathbf{D}(\boldsymbol{\eta})+a^2\log(a)\,\mathbf{1}_k(\mathbf{u}^\top\mathbf{D}(\boldsymbol{\eta})).
\]
Let $\boldsymbol{\psi}_{i}(a) = \frac{\boldsymbol{\psi}_{i}}{a}$, then
\[
a\boldsymbol{\eta}+\mathbf{S}(a\boldsymbol{\eta})\mathbf{D}(\boldsymbol{\eta})\boldsymbol{\psi}_{i}(a)
= a\big(\boldsymbol{\eta}+\mathbf{S}(\boldsymbol{\eta})\mathbf{D}(\boldsymbol{\eta})\boldsymbol{\psi}_{i}\big)+\mathbf{1}_k\mathbf{c}_a^\top,
\qquad \mathbf{c}_a = a^2\log(a)\,\boldsymbol{\psi}_i(a)^\top\mathbf{D}(\boldsymbol{\eta})^\top\mathbf{u}.
\]
The warped configuration is therefore equivariant to rescaling with the same
$\sigma^2$, up to a common translation $\mathbf{1}_k\mathbf{c}_a^\top$, which is absorbed by $\mathbf{t}_i$ (rescaled and rotated). The scale is therefore not a free quantity at the level of $\boldsymbol{\eta}$, because the scale freedom is carried entirely by $\alpha_i$ at the subject level.

\subsection{Derivation of the prior on the warping coefficients}\label{App:Warping_coeff}

The likelihood depends on $\mathbf{d}_i$ only through $\mathbf{w}_i$. For an intrinsic field only the generalized increments are well defined, that is, the linear combinations of the values at $\boldsymbol{\eta}_1, \dots, \boldsymbol{\eta}_k$ that are zero for every affine function. They are given by $\mathbf{D}(\boldsymbol{\eta})^\top \mathbf{w}_i$, where $\mathbf{D}(\boldsymbol{\eta}) \in \mathbb{R}^{k \times (k-3)}$ is an orthonormal basis of the null space of $(\mathbf{1}_k, \boldsymbol{\eta})^\top$, and each column of $\mathbf{D}(\boldsymbol{\eta})^\top \mathbf{w}_i$ is Gaussian with zero mean and covariance $\sigma^2 \mathbf{D}(\boldsymbol{\eta})^\top \mathbf{S}(\boldsymbol{\eta}) \mathbf{D}(\boldsymbol{\eta})$, where $\mathbf{S}(\boldsymbol{\eta}) \in \mathbb{R}^{k \times k}$ has entries $\kappa(\boldsymbol{\eta}_h - \boldsymbol{\eta}_l)$ and is conditionally positive definite, so that $\mathbf{D}(\boldsymbol{\eta})^\top \mathbf{S}(\boldsymbol{\eta}) \mathbf{D}(\boldsymbol{\eta})$ is positive definite. Indeed, $\mathbf{D}(\boldsymbol{\eta})^\top \mathbf{w}_i = \mathbf{D}(\boldsymbol{\eta})^\top \mathbf{S}(\boldsymbol{\eta}) \mathbf{D}(\boldsymbol{\eta}) \boldsymbol{\psi}_i$, whose columns have covariance $\sigma^2 \mathbf{D}(\boldsymbol{\eta})^\top \mathbf{S}(\boldsymbol{\eta}) \mathbf{D}(\boldsymbol{\eta})$, so that \eqref{eq:psi-prior-main} is exactly the distribution induced by the prior on the continuous field, and not an approximation of it.

An orthonormal basis $\mathbf{D}(\boldsymbol{\eta}) \in \mathbb{R}^{k \times (k-3)}$ of $\ker([\mathbf{1}_k, \boldsymbol{\eta}]^\top)$ can be obtained as the set of eigenvectors of $[\mathbf{1}_k, \boldsymbol{\eta}][\mathbf{1}_k, \boldsymbol{\eta}]^\top$ associated with the zero eigenvalue, that is, as an orthonormal basis of the orthogonal complement of the column space of $[\mathbf{1}_k, \boldsymbol{\eta}]$. The prior \eqref{eq:psi-prior-main} can also be written as a Gibbs distribution whose energy is the bending energy $\operatorname{tr}(\boldsymbol{\psi}_i^\top \mathbf{D}(\boldsymbol{\eta})^\top \mathbf{S}(\boldsymbol{\eta})\mathbf{D}(\boldsymbol{\eta})\boldsymbol{\psi}_i)$, as in \citet{mardia1993image}, and $\sigma^2$ controls how far the configurations may deviate from the template, with $\sigma^2 \to 0$ forcing every configuration onto it (Figure~\ref{fig:warp}).
%The price is that uniform differences among the observations, for instance different elongations of the body, are not described by the warping and are treated as residual variation that inflates $\boldsymbol{\Sigma}$. The extension is straightforward: adding a term $\boldsymbol{\eta}\mathbf{U}_i^\top$ to $\boldsymbol{\mu}_i$, with $\mathbf{U}_i$ a symmetric traceless $2 \times 2$ matrix with Gaussian entries, keeps the model conditionally Gaussian and adds a rank-two term to the marginal covariance of Section~\ref{sec:variance}.
\clearpage
\newpage
%\subsection{Effect of the warping variance $\sigma^2$}
\section{Identification}\label{app:Identification}

The data are observed only up to similarity transformations, and the template $\boldsymbol{\eta}$ is defined only through an arbitrary reference frame, so that the parameters are not all identified by the likelihood. In more detail, as in \citet{dryden2021regression, di2024bayesian}, the likelihood is unchanged by each of the following transformations.

\noindent \textbf{Translation}
Let $\mathbf{c}\in\mathbb{R}^2$ and $\boldsymbol{\eta}\mapsto\boldsymbol{\eta}+\mathbf{1}_k\mathbf{c}^\top$. This implies that $\mathbf{t}_i^\top\mapsto\mathbf{t}_i^\top-\alpha_i\mathbf{c}^\top\mathbf{R}(\lambda_i)$.

\noindent \textbf{Rotation} Let $\ell \in [0, 2\pi)$, $\boldsymbol{\Gamma}=\mathbf{R}(\ell)$ and $\boldsymbol{\eta}\mapsto\boldsymbol{\eta}\boldsymbol{\Gamma}$. This implies that $\boldsymbol{\psi}_i\mapsto\boldsymbol{\psi}_i\boldsymbol{\Gamma}$, $\boldsymbol{\Sigma}\mapsto\boldsymbol{\Gamma}^\top\boldsymbol{\Sigma}\boldsymbol{\Gamma}$ and $\lambda_i\mapsto\lambda_i-\ell$.

\noindent \textbf{Scale} Let $a > 0$ and $\boldsymbol{\eta}\mapsto a\boldsymbol{\eta}$. Then, $\boldsymbol{\psi}_i\mapsto\boldsymbol{\psi}_i/a$, $\alpha_i\mapsto\alpha_i/a$, $\boldsymbol{\Sigma}\mapsto a^2\boldsymbol{\Sigma}$ and $\mathbf{t}_i^\top\mapsto\mathbf{t}_i^\top-\alpha_i\log(a)\,(\mathbf{u}^\top\mathbf{D}(\boldsymbol{\eta})\boldsymbol{\psi}_i)\,\mathbf{R}(\lambda_i)$, with $\mathbf{u} = \operatorname{diag}(\boldsymbol{\eta} \boldsymbol{\eta}^\top)$ (Appendix~\ref{App:scale}).
 
The three transformations generate a four-dimensional group (two translations, one rotation, one scale) acting on the parameters. If the similarity parameters are integrated out with respect to
$\mathrm{d}\nu(g_i)$, the marginal likelihood is invariant to the same
transformations, because $\mathrm{d}\nu$ is invariant to the changes of variables above. 
Hence, $\boldsymbol{\eta}$ is identified only up to a similarity transformation, $\boldsymbol{\Sigma}$ only up to the orientation and scale of $\boldsymbol{\eta}$, and only the ratios $\alpha_i/\alpha_j$ and the differences $\lambda_i - \lambda_j$ of the subject-level parameters are identified. Moreover, $\boldsymbol{\theta}$ and $\boldsymbol{\beta}$ enter the likelihood only through $\boldsymbol{\eta}$ and are not identified individually, since a rotation of $\boldsymbol{\eta}$ can be obtained, at least approximately, by shifting the angles, and a translation by moving the polar origin, which changes angles and radii jointly; for this reason the identification is carried out on $\boldsymbol{\eta}$.

Following \citet{dryden2021regression} and \citet{di2024bayesian}, we do not constrain the sampler, and we map each posterior draw to a canonical representative of its orbit. We fix two landmarks $p \neq q$, usually the two most distant ones in the data, and align the template with the map $\boldsymbol{\eta} \mapsto \mathbf{T}_{p}\,\boldsymbol{\eta}\,\mathbf{R}(l_{q})/\|\mathbf{T}_{p}\boldsymbol{\eta}\|$, where $\mathbf{T}_{p}=\mathbf{I}_{k}-\mathbf{1}_{k}\mathbf{e}_{p}^\top$ translates landmark $p$ to the origin, $l_{q}=\operatorname{atan2}\big((\mathbf{T}_{p}\boldsymbol{\eta})_{q2},(\mathbf{T}_{p}\boldsymbol{\eta})_{q1}\big)$ is the angle that places landmark $q$ on the positive horizontal axis, and the Frobenius norm $\|\mathbf{T}_{p}\boldsymbol{\eta}\|$ fixes the scale. This is the registration of Bookstein coordinates \citep{dryden2016statistical}, except that the scale is fixed by the norm of the whole configuration instead of the distance between landmarks $p$ and $q$. The same transformation is applied to $\boldsymbol{\Sigma}$, through the map $\boldsymbol{\Sigma} \mapsto \mathbf{R}(l_{q})^\top \boldsymbol{\Sigma}\mathbf{R}(l_{q})/\|\mathbf{T}_{p}\boldsymbol{\eta}\|^2$, while $\sigma^2$ needs no alignment. The remaining parameters are transformed with the maps above, applied in sequence with $\mathbf{c} = -\boldsymbol{\eta}_p^\top$, $\ell = l_q$ and $a = 1/\|\mathbf{T}_p\boldsymbol{\eta}\|$, so that the likelihood is unchanged, and this gives the identified values of $\boldsymbol{\psi}_i$, $\alpha_i$, $\lambda_i$ and $\mathbf{t}_i$. This is the form in which the identification is applied to the parameters, and it is the one used to produce the plots of the identified quantities.

The same transformation can be applied to the observed configurations, once the subject-specific similarity has been removed, and this is how the identification acts when the covariance structure is summarized. The registered configuration is $\mathbf{Z}_i=\mathbf{T}_p\mathbf{X}_i\,\mathbf{R}(l_q)/\|\mathbf{T}_p\boldsymbol{\eta}\|$, and the likelihood of the original configurations is unchanged. Since $\mathbf{T}_p$ is not orthogonal, the covariance between landmarks is no longer the identity: the rows of $\mathbf{T}_p\mathbf{X}_i$ have covariance $\mathbf{T}_p\mathbf{T}_p^\top=\mathbf{I}_k-\mathbf{e}_p\mathbf{1}_k^\top-\mathbf{1}_k\mathbf{e}_p^\top+\mathbf{1}_k\mathbf{1}_k^\top$, which is singular because landmark $p$ is fixed at the origin. Treating the registration map as fixed, the covariance of $\mathrm{vec}(\mathbf{Z}_i)$ is
\begin{equation*}
\frac{\mathbf{R}(l_q)^\top\boldsymbol{\Sigma}\,\mathbf{R}(l_q)}{\|\mathbf{T}_p\boldsymbol{\eta}\|^2}\otimes\mathbf{T}_p\mathbf{T}_p^\top+\frac{1}{\|\mathbf{T}_p\boldsymbol{\eta}\|^2}\,\mathbf{I}_2\otimes\mathbf{T}_p\boldsymbol{\Omega}_0\mathbf{T}_p^\top,
\end{equation*}
where $\boldsymbol{\Omega}_0$ is the $k\times k$ covariance of the warping in each coordinate, which is unaffected by the rotation. This matrix is dense except for the two rows and columns corresponding to the coordinates of landmark $p$, which are exactly zero. Both the true and the estimated covariance matrices are mapped in this way before they are compared.

Aligned templates are compared through the full Procrustes distance \citep{dryden2016statistical}, obtained as the sine of the Riemannian distance. Since only the ratios of the $\alpha_i$ are identified, the size of unit $i$ relative to the sample is summarized, at each MCMC iteration, by the logarithm of the ratio between $\alpha_i$ and the geometric mean of $\alpha_1, \dots, \alpha_n$, so that values below zero indicate a unit smaller than the average, and values above zero the opposite.
\clearpage
\newpage
\section{MCMC Algorithm}
Algorithm~\ref{alg:mcmc} provides a concise but complete pseudocode of the MCMC implementation, detailing every step of the sampler. Upon publication, we will also link the GitHub repository containing the full code.
\label{app:MCMC}
\begin{algorithm}[h]
\caption{Pseudo-Algorithm for the MCMC sampler}
\label{alg:mcmc}
\begin{algorithmic}[1]
\Require data $\mathbf{X}_1,\dots,\mathbf{X}_n$, number of iterations $T$, burn-in $B$, thinning $h$, initial values and hyperparameters
\State Initialize $\boldsymbol{\gamma}$, $\boldsymbol{\phi}$, $\boldsymbol{\tau}^2=(\tau^2_1,\tau^2_2)$, $\sigma^2$, $\boldsymbol{\Sigma}$, $\boldsymbol{\psi}_i$, $\alpha_i$, $\lambda_i$, $\mathbf{t}_i$ for $i=1,\dots,n$
\State Compute $\boldsymbol{\theta}$ from $\boldsymbol{\phi}$, $r(\boldsymbol{\theta})=\exp\{\mathbf{B}(\boldsymbol{\theta})\boldsymbol{\gamma}\}$ and $\boldsymbol{\eta}=\{r(\theta_j)(\cos\theta_j,\sin\theta_j)\}_{j}$
\For{$s=1,\dots,T$}
  \State \textbf{Smoothing variances.} Propose $\log\boldsymbol{\tau}^{2\,\ast}\sim\mathrm{N}\big(\log\boldsymbol{\tau}^2,\lambda_{\tau}\boldsymbol{\Sigma}_{\tau}\big)$; accept with the Metropolis ratio of $p(\boldsymbol{\gamma}\mid\boldsymbol{\tau}^2)\,p(\boldsymbol{\tau}^2)$ (including the Jacobian). If $s\le B$, adapt $\lambda_\tau,\boldsymbol{\Sigma}_\tau$
  \State \textbf{Spline coefficients.} Draw $\boldsymbol{\gamma}_0\sim\mathrm{N}\big(\mathbf{0},\boldsymbol{\Sigma}_{\gamma}(\boldsymbol{\tau}^2)\big)$; run one elliptical slice sampling update of $\boldsymbol{\gamma}$ with log-likelihood $\ell(\boldsymbol{\gamma})=\log p(\mathbf{X}\mid\cdot)+\log p(\boldsymbol{\psi}\mid\sigma^2,\boldsymbol{\eta})+\log p(\sigma^2\mid\boldsymbol{\eta})$, where $\boldsymbol{\eta}=\boldsymbol{\eta}(\boldsymbol{\gamma},\boldsymbol{\theta})$ ($\ell=-\infty$ if $\mathbf{K}$ is numerically singular)
  \State \textbf{Angles.} Draw $\boldsymbol{\phi}_0\sim\mathrm{N}(\mathbf{0},\mathbf{I})$; run one elliptical slice sampling update of $\boldsymbol{\phi}$, mapping each candidate to the gaps $\mathrm{softmax}(\boldsymbol{\phi})$, then to $\boldsymbol{\theta}$ by cumulative sum, and updating $\mathbf{b}(\boldsymbol{\theta})$, $\boldsymbol{\eta}$ and the warp basis; the log-likelihood $\ell$ is the same as above
  \State \textbf{Variance of the warp.} Draw $\sigma^2$ from its inverse-gamma full conditional (Gibbs)
  \State \textbf{Warping coefficients.} For $i=1,\dots,n$ draw $\boldsymbol{\psi}_i$ from its Gaussian full conditional (Gibbs)
  \For{$i=1,\dots,n$}
    \State \textbf{Rotation and translation.} Propose $\lambda_i^\ast\sim\mathrm{N}(\lambda_i,\varsigma_i^2)$; accept with the Metropolis ratio of $p(\mathbf{X}_i\mid\lambda_i,\cdot)$ with $\mathbf{t}_i$ integrated out. If accepted, set $\lambda_i\gets\lambda_i^\ast$ and draw $\mathbf{t}_i$ from its Gaussian full conditional given $\lambda_i^\ast$. If $s\le B$, adapt $\varsigma_i^2$
  \EndFor
  \State \textbf{Sizes.} For $i=1,\dots,n$ propose $\log\alpha_i^\ast\sim\mathrm{N}(\log\alpha_i,\varrho_i^2)$ and accept with the Metropolis ratio. If $s\le B$, adapt $\varrho_i^2$
  \State \textbf{Covariance.} Draw $\boldsymbol{\Sigma}\sim\mathrm{IW}\Big(\nu+kn,\ \boldsymbol{\Psi}_0+\sum_{i=1}^n\alpha_i^{-2}\mathbf{R}_i\mathbf{E}_i^\top\mathbf{E}_i\mathbf{R}_i^\top\Big)$ (Gibbs), with $\mathbf{E}_i=\mathbf{X}_i-\mathbf{m}_i$, $\mathbf{m}_i$ the current mean configuration of unit $i$ (including $\mathbf{t}_i$) and $\mathbf{R}_{i} = \mathbf{R}(\lambda_{i})$
  \If{$s>B$ \textbf{and} $(s-B)\bmod h=0$}
    \State store the current state
  \EndIf
\EndFor
\Ensure posterior samples of all parameters
\end{algorithmic}
\end{algorithm}

\clearpage
\newpage
\section{Additional results of the simulation study}\label{app:sim}

\begin{figure}[t]
\centering
\includegraphics[scale = 0.80]{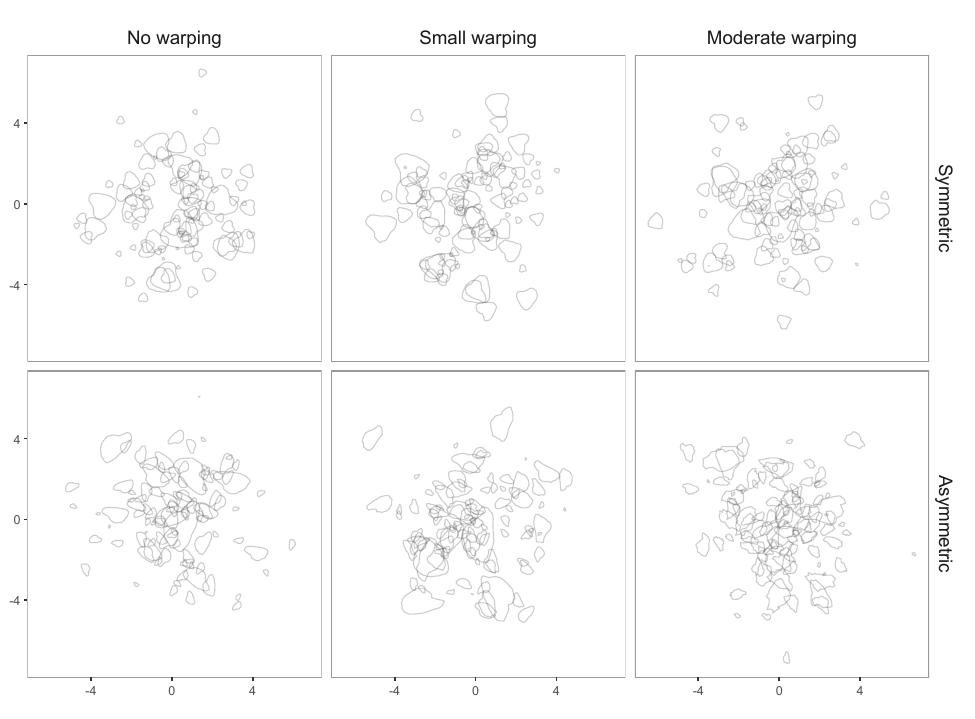}
\caption{One simulated dataset per scenario. Rows: symmetric
and asymmetric reference contour; columns: increasing intensity of individual warping. The
same replicates are shown in Figure~\ref{fig:sim_examples} after the similarity transformations
have been removed.}
\label{fig:sim_examples_bis}
\end{figure}

This appendix collects additional material on the simulation study of Section~\ref{sec:Simulation}. Table~\ref{tab:conv_scenarios} reports the convergence diagnostics of the two chains run for each dataset, summarized over the parameters and the datasets of each scenario. The maximum $\hat R$ is $1.10$ for $\boldsymbol\eta$ and $1.11$ for $\sigma^2$, and the minimum effective sample size of $\boldsymbol\eta$ ranges from $27$ to $97$ across scenarios, while for $\boldsymbol\Sigma$ and $\sigma^2$ it drops to about $30$ only in the scenario with small warping and asymmetric template, so that the coverages of the corresponding datasets should be read with care. Figure~\ref{fig:sim_examples_bis} shows the simulated datasets of Figure~\ref{fig:sim_examples} as they are observed, that is, before the similarity transformations are removed, and illustrates how widely the position, orientation and size of the configurations vary across units.
\begin{table}[t]
\centering
\scriptsize
\setlength{\tabcolsep}{1pt}
\caption{Convergence diagnostics by scenario, computed over the parameters and the datasets of each scenario. For $\hat R$, the $80$th percentile and the maximum; for the effective sample size (ESS), the minimum and the $80$th percentile.}
\label{tab:conv_scenarios}
\begin{tabular}{llcccccc}
\toprule
 & & \multicolumn{2}{c}{$\boldsymbol{\eta}$} & \multicolumn{2}{c}{$\boldsymbol{\Sigma}$} & \multicolumn{2}{c}{$\sigma^2$} \\
\cmidrule(lr){3-4}\cmidrule(lr){5-6}\cmidrule(lr){7-8}
Warp & Shape & $\hat R$ & ESS & $\hat R$ & ESS & $\hat R$ & ESS \\
\midrule
No warp     & Sym.  & (1.023, 1.092) & (27.1, 952.7)  & (1.001, 1.004) & (1764.4, 4000.0) & (1.004, 1.014) & (1719.5, 2922.7) \\
            & Asym. & (1.026, 1.099) & (41.1, 1035.4) & (1.001, 1.007) & (659.8, 4000.0)  & (1.007, 1.110) & (3014.3, 4000.0) \\
\midrule
Small warp & Sym.  & (1.015, 1.076) & (55.6, 1129.8) & (1.001, 1.009) & (2802.1, 4000.0) & (1.002, 1.008) & (2403.8, 4000.0) \\
            & Asym. & (1.016, 1.098) & (97, 1033.1)  & (1.002, 1.009) & (32.8, 4000.0)   & (1.002, 1.005) & (30, 4000)    \\
\midrule
Moderate warp & Sym.  & (1.009, 1.041) & (90.1, 1312.7) & (1.001, 1.007) & (2073.1, 3916.7) & (1.002, 1.009) & (1519.9, 3592.3) \\
             & Asym. & (1.028, 1.100) & (34.8, 742.3) & (1.003, 1.013) & (2138.0, 3557.6) & (1.004, 1.032) & (1856.1, 3457.1) \\
\bottomrule
\end{tabular}
\end{table}

\clearpage
\newpage

\section{Additional material for the applications}\label{sec:applications}

% \textcolor{red}{GIAN: If you have table and results, these need to be both cited in the text and discussed.}

This appendix describes the illustration on  fossil trilobites, and collects additional material on the application to sparid fishes and European beech leaves of Section~\ref{sec:Application}.

\subsection{European beech leaves}\label{sec:leaves}
\begin{figure}[t]
\centering
\includegraphics[scale = 0.8]{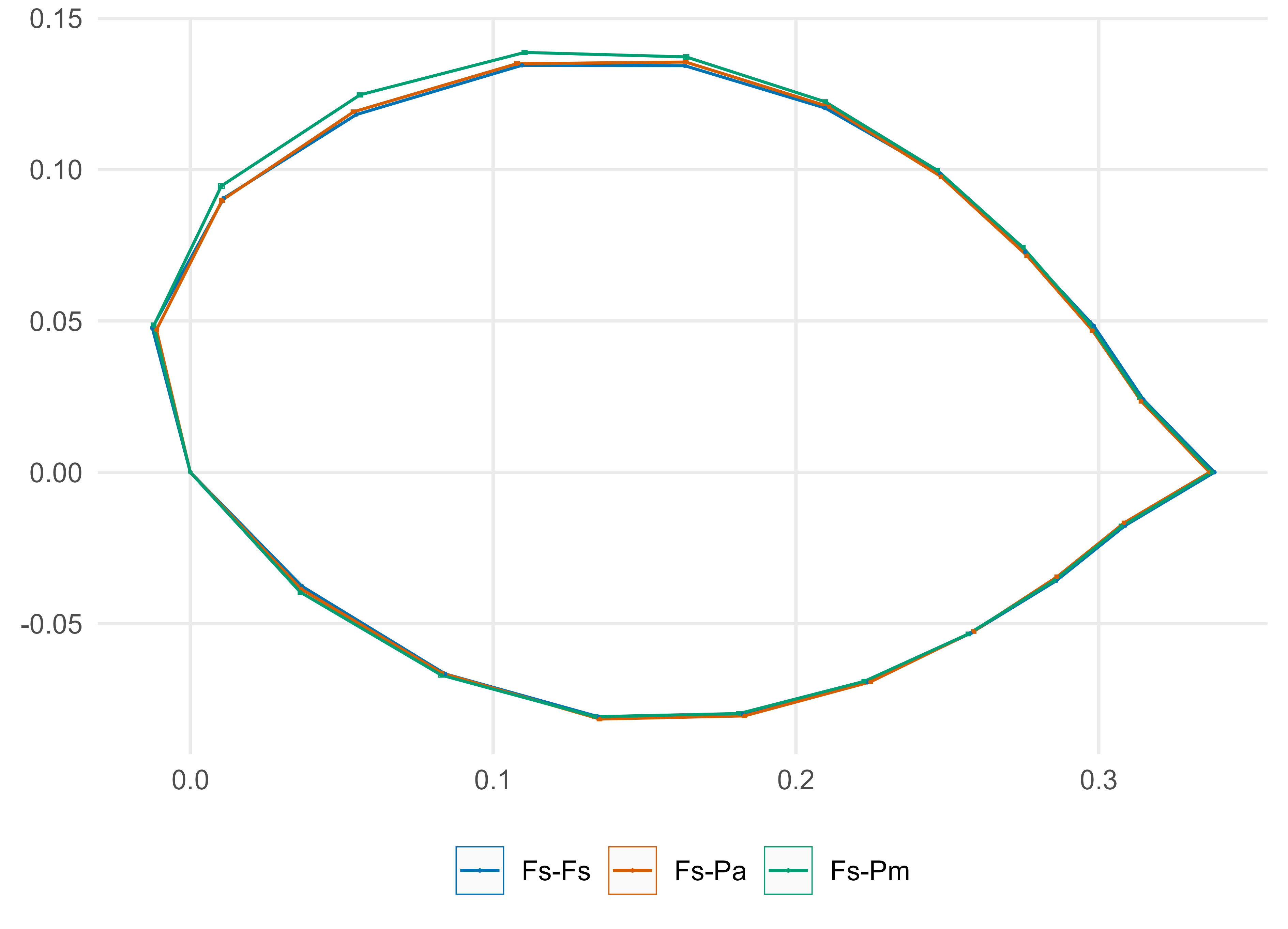}
\caption{Posterior mean shapes of the beech leaves conditional on the pot mixture species. The beech leaf mean shape mixed with Norway spruce (Pa), Douglas fir (Pm), or another European beech (Fs). 
%\textcolor{red}{[TO DO: complete the caption.]}
}
\label{Fig:Mean_leaves}
\end{figure}

This appendix collects additional material on the application of Section~\ref{sec:Application_leaves}. Table~\ref{tab:leaves} reports the number of leaves per combination and treatment level, and Figure~\ref{Fig:Mean_leaves} shows the identified posterior mean shapes with $95\%$ credible intervals for the three mixtures. 
The raw image data can be found at \href{https://doi.org/10.25625/6FRA3M}{https://doi.org/10.25625/6FRA3M}. The processed data containing the labelled landmarks can be installed in the gitlab repository \href{https://gitlab.gwdg.de/kneib-group/research/fsleaves}{https://gitlab.gwdg.de/kneib-group/research/fsleaves}.

\begin{table}[t]
\centering
\caption{Total number of leaves per species combination and treatment level.}
\label{tab:leaves}
\begin{tabular}{lrrrr|r}
\hline
Mixture & Con & Wr & Na & WrNa & Total \\
\hline
Fs-Fs & 621 & 580 & 982 & 705 & 2888 \\
Fs-Pa & 306 & 305 & 122 & 304 & 1037 \\
Fs-Pm & 204 & 204 & 203 & 205 & 816 \\
\hline
Total & 1131 & 1089 & 1307 & 1214 & 4741 \\
\hline
\end{tabular}
\end{table}

\subsection{Sparid fishes}\label{sec:fishes}
\begin{table}[t]
\centering
\caption{Number of individuals per species and life stage.}
\label{tab:sample}
\begin{tabular}{lrrr}
\hline
Species & Juveniles & Adults & Total \\
\hline
\textit{D.~annularis} & 106 & 21 & 127 \\
\textit{D.~puntazzo}  &  48 & 18 &  66 \\
\textit{D.~sargus}    &  82 & 38 & 120 \\
\textit{D.~vulgaris}  &  55 & 22 &  77 \\
\hline
Total                 & 291 & 99 & 390 \\
\hline
\end{tabular}
\end{table}
\begin{table}[t]
\centering
\caption{Posterior mean and $95\%$ credible interval of the full Procrustes
distance between the juvenile and adult mean shapes of each species.}
\label{tab:stage}
\begin{tabular}{lccc}
\hline
Species & Mean & \multicolumn{2}{c}{$95\%$ CI} \\
\hline
\textit{D.~annularis} & 0.113 & 0.097 & 0.131 \\
\textit{D.~puntazzo}  & 0.102 & 0.071 & 0.127 \\
\textit{D.~sargus}    & 0.086 & 0.076 & 0.096 \\
\textit{D.~vulgaris}  & 0.125 & 0.112 & 0.138 \\
\hline
\end{tabular}
\end{table}

\begin{figure}[t]
    \centering
    \includegraphics[scale = 0.45]{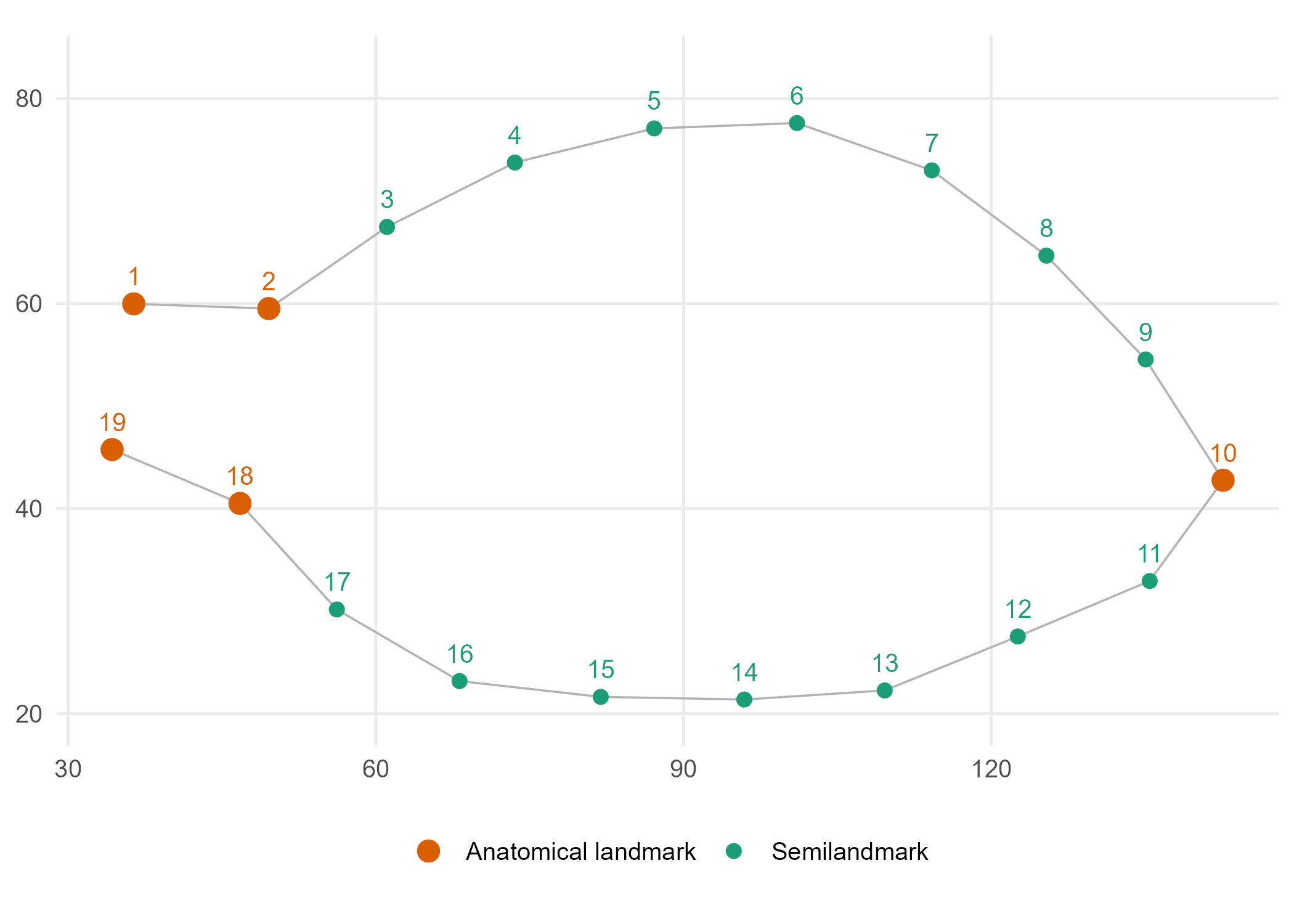}
    \caption{Example of a fish with defined anatomical landmarks in orange and equispaced semi-landmarks in blue. }
    \label{fig:fish}
\end{figure}

% \begin{figure}[t]
% \centering{\includegraphics[scale=0.65]{Plot/warping_sargus.png}} \caption{Joint model for \textit{D.~sargus}: posterior mean of the shared boundary $\boldsymbol{\eta}$ (dashed line) and posterior mean of the warped configuration $\boldsymbol{\eta}+\mathbf{w}_i$ (solid line) for one adult and one juvenile specimen. \textcolor{red}{Don't think this is needed. If we wsnt to keep it, remove warping and use the right letter}}\label{Fig:Warp_Sargus}
% \end{figure}
This appendix collects additional material on the application of Section~\ref{sec:Application_Fishes}. Table~\ref{tab:sample} reports the number of specimens per species and life stage, and Figure~\ref{fig:fish} shows the landmarks on one specimen, with the five anatomical landmarks and the $14$ semilandmarks equally spaced between them. Table~\ref{tab:stage} reports the posterior mean and the $95\%$ credible interval of the full Procrustes distance between the juvenile and the adult mean shapes of each species, which are discussed in Section~\ref{sec:Application}. 

% Figure~\ref{Fig:Warp_Sargus} refers to the joint model for \textit{D.~sargus}, and compares the shared boundary with the warped configurations of one adult and one juvenile specimen, which show how the joint model describes the departures of the two life stages from a common boundary through smooth displacements of the landmarks.

\subsection{Trilobites}\label{sec:Trilobites}
\begin{figure}[t]
\centering
\includegraphics[width=0.8\textwidth]{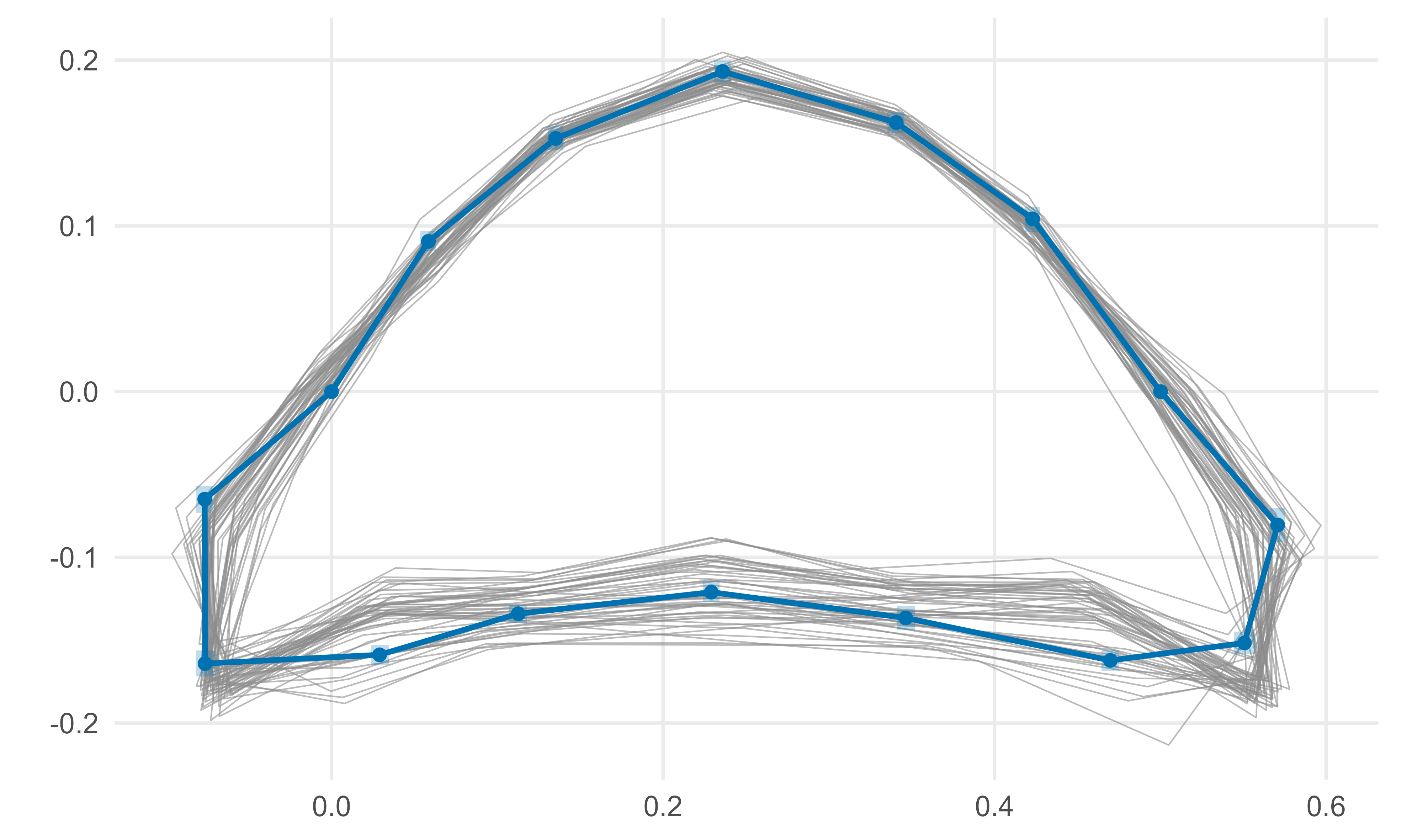}
\caption{Identified posterior mean shape of the shared boundary $\boldsymbol\eta$ for the
trilobite cephalic outlines (blue line), with pointwise $95\%$ credible rectangles for each
landmark (shaded). The grey lines are the observed outlines, registered on the posterior
 mean by Procrustes alignment.}
\label{fig:trilobites}
\end{figure}
We consider the \emph{trilobites} dataset from the \href{https://momx.github.io/Momocs/}{Momocs} package \citep{bonhomme2014momocs}. Trilobites are an extinct class of marine arthropods that were abundant throughout the Palaeozoic, and their mineralized exoskeleton, divided into \textit{cephalon}, \textit{thorax} and \textit{pygidium} \citep{salter1864monograph}, is well preserved in the fossil record, so that their outlines can be recovered from images of the specimens. The dataset comes from palaeontology and not from living organisms, and the cephalic outlines are close to star-shaped with respect to an interior point, as assumed for the shared boundary in Section~\ref{sec:shared-mean}. We work with $50$ cephalic outlines, each described by $16$ corresponding points along the boundary, and the sample allows us to examine whether the decomposition into a shared boundary, smooth individual deformations and residual variation can also describe the morphological variation among fossil specimens. Figure~\ref{fig:trilobites} shows the posterior mean of the shared boundary, with pointwise credible regions for the landmarks, together with the observed outlines registered on it.
We set $J=15$ and use inverse gamma priors on $\tau_1^2$ and $\tau_2^2$ with $a_\tau=1$ and $b_\tau=10^{-5}$, an inverse gamma prior on $\sigma^2$ with $a_\sigma=10$ and $b_\sigma=1\times10^{-4}$, an inverse Wishart prior on $\boldsymbol\Sigma$ with $a_\Sigma=4$ and $b_\Sigma=0.01$, and a Gaussian prior on $\boldsymbol\phi$ with mean $\mathbf m_{\boldsymbol\phi}=\mathbf 0$ and covariance $\boldsymbol\Lambda_{\boldsymbol\phi}=\mathbf I_k$. Finally, the MCMC sampler is run for $3\times10^{5}$ iterations, of which the first $1\times10^{5}$ are discarded as burn-in, and one draw every $100$ is kept thereafter, which leaves $2000$ posterior samples.

The posterior estimate of the warping variance is $1.75\times10^{-6}$, with a $95\%$ credible interval of $[8.7\times10^{-7},\,3.5\times10^{-6}]$. It is very small, so that individual deformations are negligible and the outlines are well described by the shared star-shaped boundary alone. The two spline variances have posterior medians of $6.4$ and $2.9$, with $95\%$ credible intervals of $[2.7,\,21.4]$ and $[0.9,\,27.2]$. These values are large, especially the upper ends of the intervals, which suggests that the shared boundary is neither very smooth nor very symmetric. To assess how well the shared boundary reproduces the observed outlines, we compute, for each posterior draw, the average Procrustes distance between the posterior predictive distribution and the $50$ observed outlines. The posterior median of this quantity is $0.118$, with a $95\%$ credible interval of $[0.101,\,0.147]$, indicating that the estimated mean shape reconstructs the observed outlines reasonably well. Together with the very small warping variance, this suggests that most of the remaining variation among specimens is residual rather than due to systematic individual deformations.
\end{document}